\documentclass[twocolumn,twocolappendix]{aastex701}
\makeatletter
\renewcommand{\nocite}[1]{}
\makeatother
\usepackage{amsmath}
\usepackage{xcolor}
\let\tablenum\relax
\usepackage{textgreek}
\usepackage{calc}
\usepackage{booktabs}

\usepackage[utf8]{inputenc}
\usepackage[english]{babel}

\newcommand{\AR}{\ensuremath{\mathcal{A}_{\mathrm{R}}}}
\newcommand{\Psplit}{\ensuremath{P_\mathrm{split}}}
\newcommand{\AM}{\ensuremath{\mathcal{M}}}
\newcommand{\pipop}{\ensuremath{\pi_\mathrm{pop}}}
\newcommand{\ARbar}{\ensuremath{\bar{\mathcal{A}}_{\mathrm{R}}}}
\newcommand{\NT}{\ensuremath{N_\mathrm{trial}}}

\newcommand{\falc}{\texttt{FALC}}
\newcommand{\cmaes}{\texttt{CMA-ES}}
\newcommand{\alcdef}{\texttt{ALCDEF}}
\newcommand{\lcdb}{\texttt{LCDB}}

\usepackage{comment}
\usepackage{placeins}
\usepackage{hyperref}
\usepackage{orcidlink}
\hypersetup{
    unicode, 
    colorlinks=true,
    linkcolor=linkcolor,
    citecolor=linkcolor,
    filecolor=linkcolor,
    urlcolor=linkcolor,
}
\usepackage{color,colortbl}
\definecolor{linkcolor}{rgb}{0.0,0.3,0.5}
\usepackage{tensind}
\providecommand{\tensordelimiter}[1]{}
\tensordelimiter{?}
\DeclareGraphicsExtensions{.bmp,.png,.jpg,.pdf}
\usepackage{verbatim}
\usepackage[normalem]{ulem}
\usepackage{orcidlink}
\usepackage{enumitem}
\usepackage{natbib}
\providecommand{\orcidlink}[1]{}
\usepackage{soul}
\usepackage{dsfont, mathtools}
\usepackage[T1]{fontenc}

\graphicspath{ {./figs/} }

\begin{document}
\title{Efficient Bayesian Cadence Design for Single-Night Asteroid Rotation-Period Recovery}

\author[orcid=0009-0009-5524-1593]{Henry Zimmerman}
\email[show]{henry.s.zimmerman@gmail.com}
\affiliation{Phillips Academy, Andover, MA, 01810}
\begin{abstract}
   Survey photometry often gives the wrong rotation period for an asteroid, partly because of aliasing: only 59.7\% of ZTF period solutions matched high-quality references \citep{gowanlockAsteroidPeriodSolutions2024}. \citet{kramerRemovingAliasesTimeseries2023} found that aliasing patterns depend on each survey's cadence, so cadence design can prevent aliased period solutions. However, current aliasing metrics are poorly suited to cadence design. Window function criteria, like the one \citet{bellCadenceReduceAliasing2018} proposed for LSST, ignore the periods and shapes of light curves, and Monte Carlo simulations are expensive and noisy optimization targets. I present \textit{alias mass}, the share of probability that falls on periods more than 5\% from the true period, averaged over a population of real asteroid light-curve shapes and 16 rotation phases, without noise simulation. Using 165 asteroids from the merged \alcdef{} and \lcdb{} databases, alias mass ranks random 12-exposure cadences in nearly the same order as a 4,096-trial Monte Carlo noise simulation (Spearman $\rho = 0.979$), with 6.0 times fewer light-curve fits than Monte Carlo of equal $\rho$. Its five top-ranked cadences have an average alias rate only 0.08 percentage points worse than the top five from the full simulation. For $N =$ 8--12 observations of held-out asteroids with periods of 2.2--8 hours in one simulated 8-hour night, cadences designed using alias mass recover 9.5--18.5\% more periods than log spacing and 18.4--35.2\% more than uniform spacing. Recommended cadences for $N = $ 8--12 and fully reproducible code are released.
\end{abstract}


\section{Introduction}
\label{sec:intro}

An observer who cycles through several asteroids in one night can only observe each asteroid a few times. The timing of those exposures affects whether the rotation period can be recovered, because poorly chosen times let a wrong period fit the data better than the true period. This paper shows how to choose cadences that improve period recovery for a population of real asteroid light-curve shapes, using $N = 8$--12 exposures in one 8-hour night as a test case.

Rotational periods constrain density, shape, and dynamical behavior of asteroids; asteroids larger than 150m in diameter never rotate faster than 2.2 hours without internal cohesion, implying most asteroids are rubble piles    \citep{pravecFastSlowRotation2000, pravecAsteroidRotations2002}.  With a known period, an asteroid's shape and spin axis can then be determined with light curve inversion \citep{durechAsteroidModelsReconstructed2018, durechInversionAsteroidPhotometry2019}, and albedo variation can be modeled \citep{reedShapesAlbedoVariations1995}. New large scale surveys such as TESS \citep{vavilovRotationPeriodsAsteroids2025} and LSST \citep{lsstsciencecollaborationScienceDrivenOptimizationLSST2017} are now collecting time-series asteroid photometry for thousands of asteroids at a time, providing significant need for ground-based follow-up observations. Single-night scenarios are most common in near-Earth asteroid follow-up \citep{thirouinMissionAccessibleNearEarth2016}, and many more NEAs will be discovered after late 2027, once NEO Surveyor launches \citep{jplNEOSurveyor2026};  an asteroid may only be bright enough for photometry during a close approach to characterize its physical properties, including its rotation period \citep{thirouinMissionAccessibleNearEarth2018}.  Yet, brightness is not the only determinant of period recovery: light curve analyses are vulnerable to aliases that cadence design either suppresses or reinforces.

\subsection{Aliasing in Asteroid Campaigns}

Cadences used for surveys and observing runs lead to high rates of aliasing, both from intra-night window function structure and from the diurnal sampling combs of multi-night campaigns. This aliasing is only partially predicted by signal-agnostic window function structure itself for asteroid period recovery, as the aliasing is caused by the convolution (Equation~\ref{eq:conv_theorem}) in frequency space of the spectral structure of the observing cadence with the frequency spectra of harmonic-rich light curves of asteroids~\citep{vanderplasUnderstandingLombScargle2018}. Due to that structure, \citet{kramerRemovingAliasesTimeseries2023} recommended performing studies to characterize aliasing on each large survey cadence.

Space-based TESS light curves avoid the daily gaps of ground-based photometry \citep{gowanlockAsteroidPeriodSolutions2024}, yet \citet{vavilovRotationPeriodsAsteroids2025} found unique, unambiguous periods for only 4,366 of 9,912 TESS asteroids (44.0\%). Most of the other asteroids were too noisy for a precise period, 
while 492 (5.0\%) had more than one possible period. \citet{gowanlockAsteroidPeriodSolutions2024} determined that only 59.7\% of sparse ZTF light curves' period solutions matched high-quality references. The Thousand Asteroid Light Curve Survey \citep[TALCS;][]{masieroThousandAsteroidLight2009} detected 828 main-belt asteroids with CFHT, of which 278 had photometry good enough for a period fit (cutoff at $g' \approx 21$, S/N $\approx 15$); 54 of those 278 showed no variation above the noise. 
Even on the subset with adequate photometry, aliasing remained a major source of recovery error \citep{masieroThousandAsteroidLight2009}, and \citet{warnerUsingSparsePhotometric2011a} often found ambiguous periods in simulated sparse light curves. It follows that in order to recover more asteroid periods, we must collect photometry in a way designed to enable more reliable period recovery, rather than only addressing aliasing post-hoc.

\subsection{Aliasing Mitigation \& Cadence Design: Prior Approaches}

Current approaches to alias mitigation are either preventative or post-hoc. \textit{Post-hoc} methods attempt to identify and remove aliased solutions \textit{after} period recovery;
\citet{kramerRemovingAliasesTimeseries2023} compared four of these methods on ZTF and LSST SSPDB asteroid datasets and found the best method differed between the two datasets.
 \textit{Preventative} methods attempt to design cadences that avoid aliases in the first place. \citet{saundersOptimalPlacementLimited2006} showed that tuning spacing of geometrically spaced observations substantially reduce aliasing relative to uniform spacing on sinusoidal signals, and \citet{masieroThousandAsteroidLight2009} spaced TALCS exposures asymmetrically, with 2--17\,min between exposures and irregular gaps between nights, to reduce aliasing and extend period sensitivity, and measured recovery efficiency on 100,000 synthetic ellipsoid light curves.\footnote{The TALCS spacing was chosen by hand rather than optimized against a recovery loss.}  \citet{bellCadenceReduceAliasing2018} proposed a window-function-driven daily scheduler input for LSST, and \citet{johnstonOptimizingObservingSequence2005} designed observing sequences for period recovery using a Bayesian-motivated phase coverage metric, but none of these approaches account for the multi-harmonic light curves characteristic of asteroids \citep{vanderplasUnderstandingLombScargle2018} by using empirical priors.

Decision-theoretic approaches in astronomical observing are largely limited to exoplanet follow-up: \citet{loredoBayesianAdaptiveExploration2004}, \citet{loredoBayesianMethodsAnalysis2012}, and \citet{fordADAPTIVESCHEDULINGALGORITHMS2008} maximize the expected information gain about a planet's orbit, \citet{balsalobre-ruzaKOBEsimBayesianObserving2023} maximize the Bayesian evidence for a candidate exoplanet period, and \citet{baluevOptimalStrategiesRadial2008a} uses Fisher, Shannon, and KL information to refine orbits and separate alias periods. However, these methods optimize information or evidence rather than correct period recovery, and they adapt to each target's existing data rather than design a cadence for a population. More specifically, none of these prior efforts combine a decision-theoretic objective designed around model misspecification with a population prior.

\subsection{This Work}
Here, I aim to extend these prior efforts in aliasing reduction by analyzing the simplified case of a single observing night, with the goal of choosing observing times that maximize period recovery over a population of asteroids.

The naïve approach to this problem is to simulate the light curves over noise realizations to determine alias rates, and minimize those alias rates as a loss function. However, the cost and noise of this approach make it unattractive for \emph{design} in a large cadence space. Instead of averaging yes-or-no recoveries over noise trials to measure period recovery, I compute an analytic posterior for each light curve in a population and evaluate its \emph{alias mass}.

Alias mass evaluates cadences by which frequencies the profile posterior's mass is on for the recovery method used, over a population of real light-curve shapes. Pure window-function criteria, while cheap and analytic, consider only the cadence and not the light curves, whereas Monte Carlo methods compute the fit residuals over the full period grid for every noise realization but retain only a Bernoulli outcome from each realization. Alias mass bridges both, ranking cadences using posterior information determined by the spectral window content of the cadence and weighted by the asteroids. 

Furthermore, alias mass does so noiselessly, analytically, and with near-zero regret in alias rate compared to noise simulations. Across $N = 8$--12, alias mass ranks cadences in nearly the same order as a 4,096-trial Monte Carlo simulation (Spearman $\rho = 0.93$--0.98), and at $N = 12$ it requires six times fewer light-curve fits than Monte Carlo of equal $\rho$. Employing this ranking correlation, designs found using alias mass achieved 9.5--18.5\% (relative) higher simulated period recovery rates than log spacing (18.4--35.2\% higher than uniform spacing). \cmaes{} optimizes each design specifically for the population, loss function, and observing configuration used here, so these gains carry over to held-out asteroids from the same population, but a different population, loss function, or configuration calls for a new optimization rather than reusing these cadences. Unlike a simulated alias rate, alias mass also has an exact gradient with respect to the exposure times, which I verified against finite differences. \cmaes{} does not need the gradient for the small $N$ used in this paper, but gradient-based optimizers can use the gradient to design larger cadences. The following sections detail the theoretical framework behind why alias mass works, how I validated it, what I found, and what I think these results mean.

\section{Theoretical Framework}

\subsection{Fourier Theory Motivation}
\label{subsec:fourier_theory}
Period recovery methods, including an implementation of the \citet{harrisPhotoelectricObservationsAsteroids1989} \falc{} algorithm which I will use, find the frequencies that best represent periodic variation with frequency $f$ in the signal we observe, $y(t)$.  Given each asteroid's intrinsic light curve from our viewing geometry $g(t)$ and an observation window function $w(t)$, the signal $y(t)$ we observe is given by $y(t) = g(t) \times w(t)$. You can think of $y(t)$ as $g(t)$ masked by $w(t)$. In Fourier space, this becomes by the convolution theorem

\begin{equation}
    \label{eq:conv_theorem}
    \mathcal{F}\{y(t)\} = \mathcal{F}\{g(t)\} \ast \mathcal{F} \{w(t)\}
\end{equation}

 Since each observation has some $t_\mathrm{exp}$ which is much less than the observing night $\Delta t_\mathrm{obs}$, we can approximate $w(t)$ as the sum of Dirac delta functions $\delta(t-t_j)$, so the normalized window power $|W(f)|^2$ of $w(t)$ with observations $\{t_j\}_{j = 1}^N$ at a specific frequency $f$ is given by

\begin{equation}
    \label{eq:window}
    |W(f)|^2 = \frac{1}{N^2}
    \left| 
    \sum_{j = 1}^N e^{-2\pi i f t_j} 
    \right| ^2
\end{equation}

Due to the dependence of $y(t)$ on our window function $w(t)$ and its Fourier transform, $|W(f)|^2$ can describe how our observation times influence the frequencies we observe in our data. However, the coupled relationship between our best light curve models $g(t)$, the window $w(t)$, and residual noise we have not yet modeled in the resulting $y(t)$ is not well understood, especially in frequency space. It follows that attempts to design cadences that suppress aliasing necessarily must be based not only on $W(f)$, but also on how specifically it convolves with $\mathcal{F}\{g(t \mid (\tilde{\boldsymbol{\theta}}, P) \sim \pipop)\}$, with $\pipop$ derived from the signal class(es) the cadence is designed for.

\subsection{Motivating Optimization Problem}
\label{subsec:optimization_problem}
I frame the optimization problem as such: for an 8-hour continuous observing window, given some $N \in \{8, \ldots, 12\}$ observations and a training set of representative asteroids, I find the cadence $\boldsymbol{\xi}$ that produces the lowest alias rate $\AR$ for a held-out population of asteroids, given Gaussian noise $\sigma = 0.04 \, \mathrm{mag}$. Each observation time $t_j$ is separated by at least 15 minutes
\footnote{The choice of this constraint is somewhat arbitrary; 3 or 5 or 10 minutes could easily be justified as well. In this case, though, 15 is chosen as a conservative maximum of exposure time plus overheads from slew time, human execution, etc. I gladly invite reruns of the publicly available code linked in the Code Availability section with whichever hyperparameters or modifications you desire to use.}
and the first and last are pinned to the start and end of the 8-hour night, respectively, giving $N-2$ free exposure times. I define aliasing as achieving a best fit period solution that disagrees with the true period by 5 percent or more as defined in Section~\ref{subsubsec:falc_recovery}.

\subsection{Alias Rate As Simulated Bayes-Risk}
\label{subsec:proxy_theory}
The alias rate $\AR$ is defined as the Bayes Risk of \falc{} period recovery under the 0-1 tolerance window over some light curve distribution over $(\tilde{\boldsymbol{\theta}}, P)$,
\begin{equation}
    \label{eq:exact_bayes_risk}
    \AR(\boldsymbol{\xi}) \triangleq 
\mathbb{E}_{(y\mid \boldsymbol{\xi}, (\tilde{\boldsymbol{\theta}},P) \sim \pipop)}
    \mathds{1}\!\left[
    \,|\hat P(y) - P| \geq \epsilon P
    \right]
\end{equation}
which is the cadence design criterion that directly matches the scientific objective of recovering the true period within a $5\%$ tolerance ($\epsilon = 0.05$) \citep{chalonerBayesianExperimentalDesign1995, tiaoBayesianConsiderationsChoice1976, lamDetermination1929Asteroid2023}. Information criteria such as Expected Information Gain \citep{lindleyMeasureInformationProvided1956}, used as the design loss in \citet{zimmermanShannonEntropyguidedCadence2026} among others \citep{ryanReviewModernComputational2016, rainforthModernBayesianExperimental2023} 
scores the posterior entropy, which equals the expected log loss at $P_\mathrm{true}$ under a \emph{properly specified model}, while providing an upper bound on the Bayes Risk of an \emph{optimal} decoder on the \emph{true} posterior \citep{hellmanProbabilityErrorEquivocation1970}. However, under a misspecified model, minimizing entropy can reward sharpening the posterior arbitrarily rather than moving posterior mass onto the true period, motivating the use of the Bayes Risk as an objective, which is chosen with the recovery method's misspecification in mind (similar to \citet{catanachMetricsBayesianOptimal2023}'s adaptation of EIG to misspecified models). For asteroids, though, we cannot (and should not pretend to) compute the Bayes Risk in Equation \ref{eq:exact_bayes_risk} exactly for the following reasons:

\paragraph{Model Misspecification.} The signal of a real asteroid is not a finite-order Fourier model. Albedo features \citep{reedShapesAlbedoVariations1995}, phase-angle evolution \citep{waszczakASTEROIDLIGHTCURVES2015}, non-principal axis rotation \citep{pravecTumblingAsteroids2005}, and correlated systematics all violate the assumptions of the  $K = 4$ Fourier truth models, so Equation \ref{eq:exact_bayes_risk} can only be evaluated on a simulated population. In addition, Equation \ref{eq:boltzman_posterior} assumes a flat prior over frequency, which differs from the population prior used in Equation \ref{eq:bayes_proxy_loss}.  Equation \ref{eq:boltzman_posterior} is thus a misspecified surrogate posterior rather than the 'true posterior', and the loss is thus an \emph{external} expected loss due to the misspecification \citep{overstallBayesianDecisionTheoreticDesign2022}.
 
\paragraph{Computational Tractability.}
The noise expectation $\mathbb{E}_{y \mid \tilde{\boldsymbol{\theta}},P,\boldsymbol{\xi}}$ in Equation \ref{eq:exact_bayes_risk} needs either forward simulation for each cadence evaluation (defeating much of the purpose of substituting in a cheap proxy) or a closed-form approximation that itself requires further assumptions.

\subsection{Alias Mass, Put Simply}

Take an asteroid's noise-free light curve at some times $\{t_j\}_{j=1}^N$. We fit the $K = 2$ Fourier model used by the period search algorithm at each trial frequency $f$. From that, we will get some $\mathrm{RSS}(f)$, which we can then use as a likelihood: a frequency is more likely if the residual is smaller. Using the noise level of the data, we can analytically determine how RSS values translate to probabilities, which dictates how sharp the posterior is. Once we have a posterior, we can then measure posterior mass at each trial frequency and determine how much of that mass is on or near the true period, and how much of it is elsewhere. Averaging over asteroids and starting rotation phases, that posterior then becomes a measure of the population. This does not give us a calibrated measure of how much absolute aliasing there will be as simulations do, but it does give us a very useful measure of how much aliasing one cadence will have in comparison to another.

Now, for a given cadence simulation with some noise realization $\delta_i$, a Monte Carlo simulation for period recovery gives a Bernoulli value, corresponding to at most 1 bit of information about recovery: is the frequency on the grid with the lowest RSS value near the true period, yes or no? In contrast, for the same alias rate RSS computations over the frequency grid, low-cost, analytic $p$ calculations for each grid point represented by the scalar alias mass  give a full posterior distribution over $f$. These analytic computations are derived in Sections~\ref{subsec:profile_likelihood}--\ref{subsec:alias_mass}.

\subsection{The \falc{}  $\chi^2$ Profile Likelihood}
\label{subsec:profile_likelihood}

To maximize the probability of recovering the correct period (within the 5\% period tolerance described in Section~\ref{subsubsec:falc_recovery}), we first need to understand \textit{how} exactly that period information is used to determine our scientific objective: $\AR$, the alias rate. Information about the period is given by a set of photometric observations of a given light curve at some times, represented by a set of $N$ photometric measurements $\{t_j, m_j, \sigma_j\}_{j=1}^N$. A prevalent approach to asteroid period recovery is the \citet{harrisPhotoelectricObservationsAsteroids1989} \falc{} algorithm, which finds the frequency that minimizes the  $\chi^2$ statistic of a $K$-degree Fourier fit  over a defined frequency grid (see Section~\ref{subsubsec:falc_recovery}). In the one night case (thus neglecting zero-point adjustments), the \falc{} algorithm fits the model

\begin{equation}
    \label{eq:falc}
    \hat m(t; f, \boldsymbol{\theta}) = m_0 + \sum_{k=1}^K 
    \left[
    a_k \cos (2\pi k ft) + b_k \sin (2\pi kft)
    \right]
\end{equation}
\begin{equation*}
    \boldsymbol{\theta} = (m_0, a_1, b_1, ..., a_K, b_K)
\end{equation*}

to the photometric measurements at each trial frequency $f$. If noise is assumed Gaussian,\footnote{This is a non-trivial assumption, see Section \ref{subsec:limtations}.} minimizing

\begin{equation}
        \label{eq:chi_squared_falc}
        \chi^2(f) = \min_{\boldsymbol{\theta}} \sum_j \left[ \frac{(m_j - \hat m(t_j; f, \boldsymbol{\theta}))^2}{\sigma_j^2} \right]
\end{equation}
over the Fourier coefficients $\boldsymbol{\theta}$ is maximum-likelihood estimation at each given $f$, and $\chi^2$ is the profile statistic. As I assume uniform per-point noise $\sigma_j = \sigma$, $\chi^2 (f) = \mathrm{RSS}(f)/\sigma^2$, where $\mathrm{RSS}(f)$ is the residual sum of squares of the best-fit Fourier model at that frequency. The profile likelihood is then
\begin{equation}
    \label{eq:falc_profile}
    \mathcal{L}_\mathrm{prof} \propto \exp 
    \left[
    \mathrm{-RSS}(f)/(2\sigma^2)
    \right]
\end{equation}

\subsection{The Profile Posterior Over Frequencies}

I adopt a flat prior over the bounded frequency grid, which keeps the posterior proper, so the posterior that follows from normalizing Equation \ref{eq:falc_profile} is

\begin{equation}
    \label{eq:boltzman_posterior}
    p(f \mid y) = \frac
    {\exp\left[
    -\mathrm{RSS}(f)/T
    \right]}
    {\sum_{f' \in \mathrm{grid}}\exp\left[
    -\mathrm{RSS}(f')/T
    \right]}, \quad T = 2\sigma^2
\end{equation}
Marginalizing over the amplitudes would add a determinant (Occam) factor, which I omit as \falc{} does not use it and instead profiles over the amplitudes, leaving the profile likelihood in Equation \ref{eq:falc_profile}. The temperature (using the Boltzmann analogy from statistical mechanics) comes from the Gaussian likelihood in Equation \ref{eq:falc_profile} \citep{bretthorstBayesianSpectrumAnalysis1988}. The exponential form is also the maximum-entropy distribution subject to the constraint $\mathbb{E}\left[\mathrm{RSS}\right] = \mathrm{RSS_\mathrm{obs}}$ and the $1/T$ Lagrange multiplier \citep{jaynesInformationTheoryStatistical1957a, csiszarWhyLeastSquares1991}. However, maxent does not dictate that $T = 2\sigma^2$, which comes from the likelihood in Equation \ref{eq:falc_profile}.

\subsection{Alias Mass}
\label{subsec:alias_mass}
Here, I replace Equation \ref{eq:exact_bayes_risk} with the Bayes risk of period recovery over the profile posterior computed on the noiseless Fourier truth models, averaged over the population prior at $N_\phi = 16$ evenly-spaced phases, shifted by a fixed random offset for each asteroid. For each object, the truth model $\tilde y$ is a $K = 4$ Fourier fit with truth coefficients $\tilde{\boldsymbol{\theta}}$ at the \lcdb{} period $P$, evaluated at the cadence times $\boldsymbol{\xi}$ with initial rotation phase $\phi_0$. The recovery model is the $K = 2$ \falc{} fit of Equation \ref{eq:falc}. Correct frequencies fall between $f_\mathrm{low} = 1/\left[(1+\epsilon)P\right]$ and $f_\mathrm{high} = 1/\left[(1-\epsilon)P\right]$, with the choice of $\epsilon = 0.05$ explained in more detail in Section \ref{subsubsec:falc_recovery}. The proxy is thus

\begin{equation}
    \label{eq:bayes_proxy_loss}
   \AM \triangleq \mathbb{E}_{(P, \tilde{\boldsymbol{\theta}})\sim \pipop} 
   \mathbb{E}_{\phi_0 \sim\mathcal{U}[0,1)}\, L (P, \tilde{\boldsymbol{\theta}}, \phi_0)
\end{equation}
where $L$ is the expected 0-1 posterior loss of a single $(P, \tilde{\boldsymbol{\theta}}, \phi_0)$ realization drawn from the $\pipop$ of light curves over 16 evenly-spaced rotation phases.
\begin{equation}
    \label{eq:1ast_alias_mass}
    L \triangleq 
    1 - \sum_{f\in [f_\mathrm{low}, f_\mathrm{high}]}p(f \mid \tilde y (P, \tilde{\boldsymbol{\theta}}, \phi_0; \boldsymbol{\xi}))
\end{equation}

This combines the frequentist \emph{Asimov Dataset} \citep{cowanAsymptoticFormulaeLikelihoodbased2011} (the expected, noiseless data) and the Bayesian expected decision loss. \AM{} is the posterior expected 0-1 loss of a period recovery decision drawn from $p(f \mid \tilde y,\boldsymbol{\xi})$, evaluated at the Asimov datapoint and averaged over the population prior $\pipop$. It is not the alias rate of the \falc{} algorithm; rather, it is the expected posterior \emph{alias mass} over the Asimov population prior. I adopt the proxy because it is closed-form (a single $\chi^2$ fit per object-phase over frequency gives the strong ranking of Bayes Risk with no noise simulations), GPU-batchable over the population, differentiable with respect to the cadence parameters,\footnote{This differentiability is not used here, as it does not help tractability at small $N$} and most importantly, the \emph{object-level} misspecification, noise, and finite-sample effects that separate it from exact Bayes Risk likely substantially cancel under population averaging, which would result in the near-monotone relation with $\AR$. To test that relation, the validation strategy benchmarks $\AM$ (from here on referred to as the \emph{alias mass}) against the population-averaged noise expectation of simulated alias rate $\AR$, and reports Spearman $\rho$ and regret on a Monte Carlo reference as described in Section \ref{subsubsec:cost}.

\section{Methods}
\label{sec:methods}

I employ alias mass as a ranking proxy for alias rate over four folds of the asteroid dataset, evaluating the cadence's held out \AR{} on the fifth. The method uses five-fold \cmaes{} optimization over the alias mass \AM{} of the training prior, validated with $\AR$ on the held-out data. 

\subsection{Dataset Construction}

In order to simulate observations on light curves $g(t)$ with shape $\tilde{\boldsymbol{\theta}}$ and known true period labels $P$, I construct a database by cross referencing the \alcdef{}, which contains records of photometric asteroid observations, and the \lcdb{}, which has high-confidence period solutions for many asteroids observed in the \alcdef{}.

\subsubsection{ALCDEF}
I parsed 384,935 photometric sessions from the Asteroid Light Curve Data Exchange Format (\alcdef{})'s April 28, 2025 database release \citep{alcdefALCDEFDatabase2025} and cross-matched them with the \lcdb{}. Each \alcdef{} record that I included contains point by point Julian dates (JD), calibrated magnitudes, and instrumental uncertainties \citep{warnerAsteroidLightcurveData2021a}. Only sessions with calibrated magnitudes are kept so multi-night records can be reliably merged. For asteroids with heterogeneous entries by location, instrument, and filter, the photometric band with the greatest number of 15 minute time bins that contain data is kept; then the observing site with the most bins is kept. Entries with the exact same JD and magnitude are then removed, as an August 2025 review found almost 24,500 duplicate entries in the \alcdef{} database \citep{alcdefALCDEFDatabase2025}.

\subsubsection{LCDB}
The \alcdef{} dataset is merged with the Asteroid Light Curve Database (\lcdb{})'s 2021 release \citep{warnerAsteroidLightcurveDatabase2021}, 
using Minor Planet Center (MPC) designation numbers, names, and provisional designations (in that order) to cross-reference entries. The \lcdb{} includes rotational period solutions, along with maximum peak-to-peak amplitudes for those solutions and approximate confidence levels for them \citep{warnerAsteroidLightcurveDatabase2021}.  

\subsection{Filtering Criteria}

Using \lcdb{} designations, I filtered the dataset for period solution quality (asteroids with period quality code $\mathrm{U} \in \{3, 3-\}$ kept) to ensure reliable true period labels, amplitude ($ A\geq 0.2 \,\mathrm{mag}$) for the same reason
\footnote{It is exceedingly difficult to determine the periods of low amplitude asteroids \citep{marciniakPhotometricSurveyModelling2018}. Including them would require much more stringent quality and filtering rules that are over-restrictive for higher-amplitude asteroids and would introduce other types of biases into the dataset. I recommend future approaches use a simpler screening method that uses uncertainties from a periodic Gaussian Process for filtering; see \citet{lindbergCharacterizingSparseAsteroid2021} for an implementation of that algorithm in a period-recovery context (it remains to be applied to a \emph{filtering} pipeline for dataset construction.)}
and period within the $[2.2, 20]$ hour range. Then, I fit a fourth-order Fourier series to the \alcdef{} light curves at the \lcdb{} period and refined the remaining dataset to ensure consistency between the \lcdb{} data and the Fourier fit. Figure~\ref{fig:pipeline} (Appendix~\ref{app:supp}) shows every stage of the filtering and the number of asteroids removed for each reason.

\subsubsection{Data Quality}

A minimum number of 150 data points are required, after an initial cut at 100. A minimum number of data points per period cycle, as defined by $N_{c} = N_\mathrm{pts} \frac{P}{\Delta t_\mathrm{baseline}}$,\footnote{$\Delta t_\mathrm{baseline}$ is the observational baseline $t_{N_\mathrm{pts}} - t_1$} is required; records with $N_c < 20 $ were rejected to ensure adequate sampling of the asteroid in proportion to its period.  The phase range defined by $\phi \in  [0, 1 )$ is divided into $N_\mathrm{bins}$ equal bins, where $N_\mathrm{bins} = \mathrm{min}(200,P/ 15 \mathrm{ \ mins})$. If the fraction of bins with at least one data point is less than 0.75, the record is rejected.

\subsubsection{Period \& Fit Quality Checks}
\label{subsubsec:fourier_fit}
The \lcdb{} solution is used as the ground truth period solution. Ground truth Fourier series fitting is performed using an inverse-variance weighted least squares (IVWLS) method where $w_i = \frac{1}{\sigma^2_i}$; any asteroid with any datapoints with missing or no mag error is weighted uniformly. A zero point is fit to each night worth of data, where new nights occur when $\Delta t > 0.4$ days between two consecutive observations. This is represented by an equation of the form of Equation \ref{eq:falc}, but with an additional constrained ${z_i}$ term for modeling inter-night zero point (the night with the most points is at zero offset) and the aforementioned error weighting scheme.

I use $K = 4$, which gives 9 Fourier coefficients. The peak-to-peak amplitude of the fit $A_\mathrm{fit}$ is then compared with the \lcdb{} amplitude. If the ratio $r$ between the amplitude of the fit and the \lcdb{} amplitude $\frac{A_\mathrm{fit}}{A_{\lcdb}}$ satisfies $0.5 \leq r \leq 2.0$, the record is kept. The RMS of the residual of the Fourier fit is normalized by $\mathrm{max}\left (A_\mathrm{fit}, 0.1 \ \mathrm{ mag}\right)$ to create a scatter fraction. Records with scatter fractions greater than $0.4$ were discarded as too noisy to support reliable period recovery solutions.

I then visually inspect the Fourier fits to the remaining light curves, and reject any that significantly disagree with local slope information in the data for at least $\Delta\phi \geq 0.15$, appear aliased, contain artifacts, show significant zero-point fitting error, have slopes that disagree locally, have large phase gaps, or are otherwise underdetermined. This excluded set is saved separately, with each reason for exclusion logged.

\subsection{Data Splitting}

\subsubsection{Binning} %
Initially, I split asteroids into three bins $\{ \mathrm{short, medium, long} \}$ demarcated by period boundaries $\{2.2, 8.0, 16.0,20\,\mathrm{h}\}$.
I chose to discard the medium and long bins as effective period recovery is limited to the regime where a full rotation can be observed, here $P \leq \Delta t_\mathrm{obs} \equiv 8\,\mathrm{h}$, this study's observation baseline. I only retained that regime (the 'short bin') for further analysis. The lower boundary of the short bin is characterized by the asteroid spin barrier, which describes the minimum period a rubble pile asteroid can have: any asteroid with a period under 2.2 hours must have internal forces that prevent it from breaking apart~\citep{pravecFastSlowRotation2000}. Since I optimize over a standard 8-hour window (meant to approximate a full observing night), the bin boundaries are chosen to mimic information content. The short period bin of $P\in\left[2.2, 8\right)$ hours contains asteroids where period recovery is plausible as a full rotational cycle can be completed.

\subsubsection{Sub Bands $\Psplit$ }
\begin{figure*}[tp]
    \centering
    \includegraphics{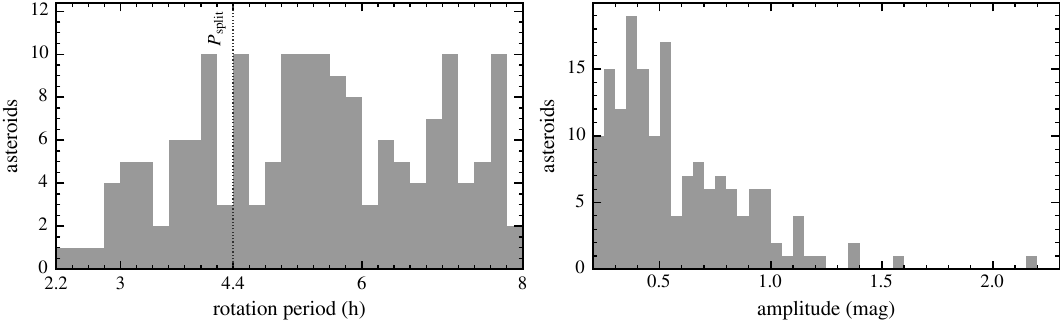}
    \caption{Histogram of the rotation period $P$ and peak-to-peak amplitude $A$ distributions of the full short bin of the corpus ($n=165$). $\Psplit$ is demarcated on the rotation period graph.}
    \label{fig:corpus}
\end{figure*}

The asteroids in the short bin are split into 2 sub bands for comparison at $\Psplit  = 2P_\mathrm{min}$, where $P_\mathrm{min} = 2.2\, \mathrm{h}$. Since the \falc{} algorithm requires a frequency grid with $f_\mathrm{min}^{\mathrm{grid}}$ and $f_\mathrm{max}^{\mathrm{grid}}$, setting $f_\mathrm{max}^{\mathrm{grid}} = \frac{1}{2.2\,  \mathrm{h}}$ at the spin barrier means the half period aliases of asteroids with $2.2 < P < 4.4\, \mathrm{h}$ ($P/2 < 2.2$\,hr) fall outside the search grid ($2/P > f_\mathrm{max}^\mathrm{grid}$), necessitating an analysis plan balanced in these sub bands. Figure~\ref{fig:corpus} shows the period and amplitude distributions of the short bin, with \Psplit{} marked.

\subsubsection{Energy Test Split Into Five Folds}
\label{subsubsec:train/test}
I divide the 165 short-bin asteroids into five folds using the multivariate energy test DISCO from \citet{rizzoDISCOAnalysisNonparametric2010, rizzoEnergyDistance2016}
 to ensure that each of the five folds are not significantly unbalanced with respect to the other four. DISCO compares the scatter between the distributions of the folds in vector space using the following variables: amplitude ratios $A_2/A_1$ and $A_4/A_1$ (with $A_k = \sqrt{a_k^2 + b_k^2}$ from Equation \ref{eq:falc}), Period $P$, and peak-to-peak amplitude. The folds are also balanced on the proportion of asteroids with $P < \Psplit$. I iterate using rerandomization following \citet{morganRerandomizationImproveCovariate2012} until the folds satisfy the condition of no difference is found in the variables of interest with $p > 0.05$, with $p = 0.459$ on the first draw (999 permutations within \Psplit).  This split is then frozen. For cadence design, cadences are designed on four folds and evaluated on the fifth fold, preventing asteroid leakage while increasing statistical power.

\subsection{Measuring the Alias Rate}

\subsubsection{Period Recovery}
\label{subsubsec:falc_recovery}

I use the \citet{harrisPhotoelectricObservationsAsteroids1989} Fourier Analysis of Light Curves (\falc{}) algorithm for period recovery. It employs a grid search across the frequency grid  to minimize the $\chi^2$ of the Fourier fit, as described in Equations \ref{eq:falc} and \ref{eq:chi_squared_falc}. The grid is over $f \in 1/[2.2, 20\,\mathrm{h}]$ and uniformly spaced in frequency, with 200 coarse points, of which the best three are each refined once on the points of a 1,000 point fine grid over the same range that fall within $f_\mathrm{c} \pm 5\Delta f_\mathrm{fine}$, where $f_\mathrm{c}$ is the coarse point and $\Delta f_\mathrm{fine}$ is the fine grid's spacing, choosing $\hat f$ from those.  I use a $K=2$ degree fit because a higher degree would leave the fit optimization poorly constrained in terms of $N_\mathrm{pts}$ versus the number of free parameters (given by $2K + 1$ in this case); $K = 2$ is also a common degree of Fourier truncation for sparse light curves, due to the ellipsoidal shape assumption \citep{waszczakASTEROIDLIGHTCURVES2015, lamDetermination1929Asteroid2023}. I do not use $\sigma$ weighting for synthetic recovery, as all induced errors have fixed variance $\sigma^2 = (0.04 \,\mathrm{mag})^2$. I use a 5\% relative period recovery tolerance shown in Equation \ref{eq:recov} after
\citet{lamDetermination1929Asteroid2023}'s determination of asteroid periods from \texttt{WISE} data, and I count half- and double-period solutions as failures. Given that the Fourier transform of observations $y(t)$ comes from the convolution theorem given in Equation~\ref{eq:conv_theorem}, all false periods are guilty as aliases until proven innocent, as the sampling window affects every aspect of frequency space in a way not easily characterizable. Due to the recovery grid's floor at $P=2.2\,\mathrm{h}$, it is  impossible to recover a $P/2$ alias  (ignoring the 5\% tolerance) below \Psplit, as shown in Section~\ref{subsec:halfperiod}.
\footnote{A recovery method with an empirical prior over the joint $\boldsymbol{\theta}, P$ distribution for asteroids would likely deal better with half and double period aliases, as they give less probable shapes. Uniform cadences would likely do better with a scoring rule allowing half-period aliases, as at $N = 12$ they put 43\% of their posterior mass on the half period against 39\% on the true period (Figure~\ref{fig:mechanism}, bottom right). Nonetheless, an optimizer with a loss function that scores P/2 and P as both correct would also likely improve under that rule.}

\subsubsection{Alias Rate Simulations}

To determine \AR{} for a cadence, we first must make a few assumptions. Each asteroid's light curve is the 4-harmonic Fourier fit from Section \ref{subsubsec:fourier_fit}, without noise and fixed throughout the 8 hour night, using the approximation that there are no phase angle changes during the simulation. I do not consider weather losses, correlated noise, exposure length (the observing cadence is modeled as the sum of Dirac delta functions as noted in Section~\ref{subsec:fourier_theory}). Every cadence evaluation is scored with the same deterministic noise for starting phase $\phi_0 \sim \mathcal{U}[0, 1)$ and per-point Gaussian noise $\delta \sim \mathcal{N}(0, \sigma^2)$, allowing for paired comparisons across cadences. Alias rate is evaluated over a set of $N_\mathrm{test}$ asteroids, from the holdout fold. The operational definition of alias rate $\AR$ described in Equation \ref{eq:exact_bayes_risk} for a given cadence and asteroid population is the average of binary outcomes $\mathcal{A}_{n, i}$ for each of $N_\mathrm{test} \times \NT$ trials ($\NT = 500$), written as: 
\begin{equation}
  \AR = \frac{1}{N_
   \mathrm{test} \NT} \sum_{n =1}^{N_\mathrm{test}}\sum_{i=1}^{\NT} \mathcal{A}_{n, i},
\end{equation}  

where ${\mathcal{A}_{n, i}}$ is the binary outcome for asteroid $n$ and noise realization $i$:

\begin{equation}
\label{eq:recov}
    \mathcal{A}_{n, i} = 
    \begin{cases}
        \displaystyle 0 & \textrm{if } |\hat P - P|/P < 0.05 \\ 
        
        \displaystyle 1 & \textrm{if } |\hat P - P|/P \geq 0.05
    \end{cases}
\end{equation}

\subsection{Validating Alias Mass as a Ranking Proxy}

\subsubsection{Temperature Calibration}
\label{subsubsec:temp_setup}
Temperature calibration is used to determine if alias mass is a good ranking proxy for true \AR{}, and if that relationship is dependent on tuning $T$ to a parametric value. Equation \ref{eq:boltzman_posterior} requires a temperature value that determines how flat or sharp the posterior is. From the profile likelihood, $T = 2\sigma^2$, but I must verify this empirically, as this does not necessarily hold under model misspecification. I run a sweep over six orders of magnitude of $T$ values and compute $\rho(\AM, \AR)$ at each.

\subsubsection{Cost Comparison}
\label{subsubsec:cost}
Here, I compare \AM{}'s cost to an equal-$\rho$ \AR{} ranking across random cadences, with $\rho$, recall, regret computed in comparison to 4,096 trial reference set $\AR^\mathrm{ref}$. Fidelity is determined as a function of projection rows, which equal $N_\phi \times N_\mathrm{ast}$ for \AM{}, and $\NT \times N_\mathrm{ast}$ for \AR{}. Ranking fidelity is defined, in terms of $\rho(\AM, \AR^\mathrm{ref})$, top-K regret in \AR{} points, and top-K recall, reported in Section~\ref{subsec:cost}.

\subsection{Five Fold Cadence Design With \cmaes{}}
\label{subsec:cadence_design}
For each holdout fold and $N$, the optimizer is initialized at 12 cadences described in Appendix \ref{subsec:initialization}.  Here, I use the Covariance Matrix Adaptation Evolutionary Strategy (\cmaes{}) algorithm (Appendix \ref{subsec:cmaes}) as a black box optimization method. For each cadence, \cmaes{} evaluates the alias mass loss function $\AM$ defined in Equation \ref{eq:bayes_proxy_loss} over the four training folds and minimizes it over the $N$ exposure times (the projection fixes the ends) by moving around observations while obeying the 15 minute gap as outlined in Appendix \ref{subsec:projection}, stopping when alias mass stops improving. From those 12 cadences, design cadence is chosen by 500-trial $\AR$ on the training folds. This process is repeated with 5 different optimizer seeds for each fold, and the held-out alias rate of the design is the mean over the five replicate winners.

\subsection{Validation}
\label{subsec:validation}
I validate the designed cadences using the fold they are not trained on, comparing them to reasonable baselines: a uniform cadence, a log cadence, and 20 random min-gap cadences for each $N$, and 10,000 random min-gap cadences for $N \in \{8, 12\}$. $20$ are compared per $N$ in cross-validation, 150 at $N = 12$ for the Monte Carlo cost comparison, and 2,000 per $N$ during $T$ calibration, and 10,000 per $N$ at $N \in \{8, 12\}$. 

Uniform cadences are commonly employed as defaults for observers, as exposure times are held constant, while log cadences are the stronger of the two spaced baselines at every $N$ (Table~\ref{tab:crossval}; defined in Appendix~\ref{subsec:initialization}). Random cadences are used as they can well-represent a reasonable interleaved cadence that is designed by criteria that is not \AM{} or related directly to asteroid period recovery.

\subsubsection{{Prior Size}}

Within each fold, the best cadence from a pool of 150 cadences is picked using a training subset of 5--107 asteroids rather than the full training set (using 64 pools and 200 shuffled subsets per size and pool). These are scored on the held-out fold against cadences chosen from the full training set of $\sim$ 131--133 asteroids, and their excesses are compared. The results are in Appendix~\ref{subsubsec:prior_size_results}.

\subsection{Designing The Recommended Cadence}
\label{subsec:recommended_cadence_design}
The cadence design process described in Section \ref{subsec:cadence_design} is repeated using the entire short bin as the training set, without splitting it into folds. This is done \emph{in-sample} and not evaluated on any holdout asteroids so we can provide a recommended cadence for observers that uses the full power of the assembled corpus. This is not meant to be prescriptive; observers are encouraged to use and adapt the code released with this paper (see Code Availability). The cadences are listed in Table~\ref{tab:recommended}.

\section{Results}
\subsection{Ranking Fidelity}
\label{subsubsec:ranking}

\begin{figure*}[tp]
    \centering
    \includegraphics{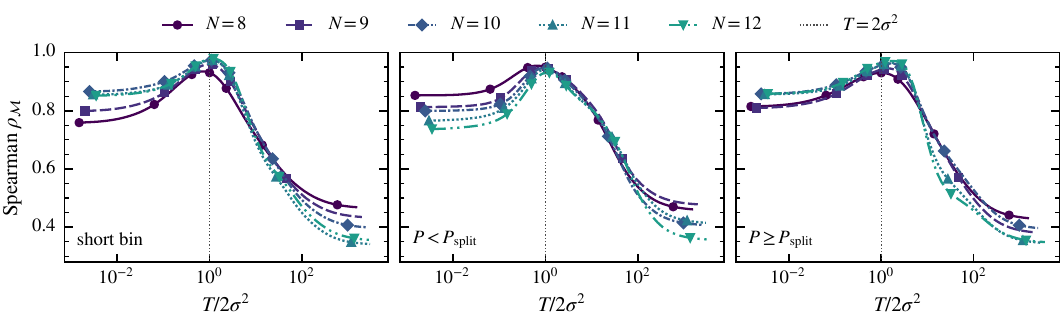}
    \caption{Calibration curves for $T$ plotted against the Spearman rank correlation $\rho_\AM$ between alias mass and alias rate on 2,000 random anchored min-gap cadences per $N$, for the short bin ($n = 165$, left), $P < \Psplit$ (44, middle) and $P \geq \Psplit$ (121, right); the horizontal axis is $T/2\sigma^2$. 4,096 noise trials are done for \AR. $T = 2\sigma^2$ is dotted.}
    \label{fig:temp_calibration}
\end{figure*}

\AM{} rank-correlates with \AR{} with Spearman $\rho$ between them equal to 0.931, 0.959, 0.973, 0.974, 0.978 from $N =$ 8--12 in the short bin. I find $\rho$ peaks near the analytic temperature, with its peak location shifting by a maximum factor of 2 and $\rho_\AM$ shifting by at most 0.008. The calibration (Figure~\ref{fig:temp_calibration}) shows a flat peak near the analytic temperature, so the temperature need not be tuned. Below \Psplit{}, $\rho_\AM$ instead falls from 0.950 to 0.931 as the spread of \AR{} decreases with $N$ from 0.065 to 0.016. The 95\% bootstrap intervals over cadences are narrow, giving $\pm 0.002$--$0.007$ for $\rho_\AM$ and $\pm 0.02$--$0.04$ for $\rho_\mathrm{H}$ in every scope and $N$.

The rank correlation of the Shannon Entropy, $\rho_\mathrm{H}$, is significantly lower than that of \AM{}, with $\rho_\mathrm{H} = $ 0.40--0.69 at the analytic temperature, and 0.42--0.72 at entropy's peak temperature. In every configuration, entropy's $\rho$ is at least 0.20 below \AM{}'s, even with entropy at its own peak temperature, aligning with the explanation of posterior entropy's inferiority given in Section \ref{subsec:proxy_theory}.

The highest sidelobe of $|W(f)|^2$ from 3\,c/d to the grid's maximum of 10.9\,c/d, equivalent to the spectral-window purity of \citet{lundMetricsOptimizationLarge2016}, ranks cadences worse than entropy in every configuration, with a Spearman correlation with \AR{} of 0.05--0.20 in the short bin. Extending the range to 21.8\,c/d gives 0.08--0.18, even though the second harmonic is the largest in 160 of the 165 light curves here, as in nearly all main-belt asteroids with amplitudes above 0.2\,mag \citep{butkiewicz-bakStatisticalAnalysisAmbiguities2017}. Averaging $|W(f - f_0)|^2$ over the alias frequencies of each asteroid, which treats its light curve as a single sinusoid at the true frequency $f_0$ \citep{vanderplasUnderstandingLombScargle2018}, raises the correlation to 0.70--0.80. The remaining gap to alias mass is consistent with the window ignoring the shapes of light curves.

\subsection{Ranking Cost}
\label{subsec:cost}

\begin{figure*}[tp]
    \centering
    \includegraphics{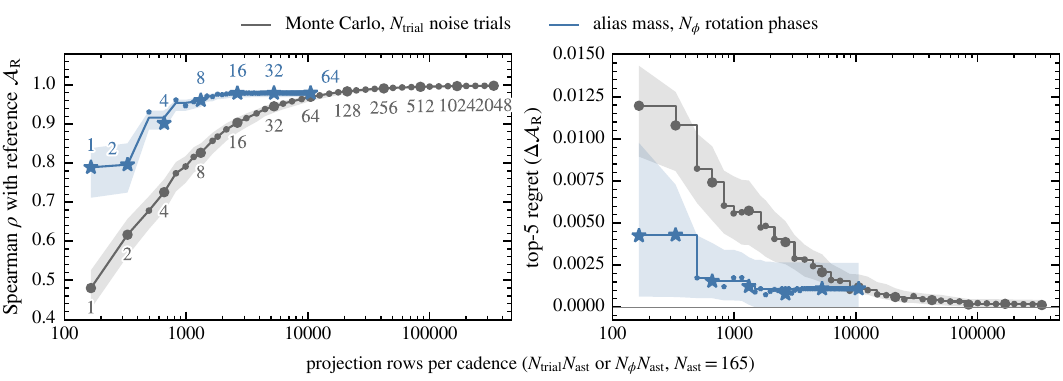}
    \caption{Ranking quality against cost for alias mass ($N_\phi$ rotation phases per asteroid) and Monte Carlo \AR{} ($\NT$ noise trials per asteroid), on 150 random min-gap cadences at $N = 12$ over the 165 short-bin asteroids. Cost is given by projection rows per cadence. Left: Spearman $\rho$ with the reference \AR{} (4,096 trials). Right: top-5 regret, the mean reference \AR{} of a method's five best cadences minus that of the reference's own five best. Each point is a run at a given budget (labeled at powers of two). The lines are monotone fits, with 95\% bootstrap intervals over cadences for their uncertainty regions. Monte Carlo needs $6.0_{-1.5}^{+2.3}$ noise trials per alias-mass phase for  $\rho$  equal to \AM{}.}
    \label{fig:proxy}
\end{figure*}

At $N_\phi = 16$ (the value near where $\rho_\AM$ plateaus), alias mass ranks the 150 cadences with $\rho = 0.979_{-0.011}^{+0.004}$ against the 4,096-trial reference, where two independent references agree at 0.998. Its first pick is the reference's fourth-best cadence, and it picks 3 of the reference's top 5 and 7 of its top 10, with top-5 and top-10 regret of 0.0008 and 0.0006 in \AR{}. Monte Carlo needs $6.0_{-1.5}^{+2.3}$ trials per alias-mass phase to match it, approximately 96 noise trials against 16 phase evaluations (Figure~\ref{fig:proxy}). Both project onto the same coarse grid: here the Monte Carlo \AR{} recovers each period on the coarse grid alone, without the refinement of Section~\ref{subsubsec:falc_recovery}, so a projection row costs the same in each. With matched implementations on an NVIDIA T4, alias mass at $N_\phi = 16$ takes 2.2\,ms per cadence and Monte Carlo at parity ($\NT = 96$, interpolated between the 91- and 108-trial budgets) takes 9.7\,ms [7.8, 12.7], a wall-time ratio of $4.5\,[3.6, 5.8]$. Wall-time ratios depend on hardware and implementation, while the projection-row ratio does not and its lower bound should hold across fair comparisons at $N = 12$.

Alias mass begins with a much higher correlation than Monte Carlo \AR{}, with $\rho = 0.789$ at $N_\phi = 1$ while Monte Carlo only reaches 0.5. $N_\phi = 16$ is chosen as it is approximately where \AM{} plateaus at $\rho = 0.979$, with $N_\phi = 32$ and 64 reaching only $\rho = 0.979$ and 0.980 at two and four times the phase evaluations. Only Monte Carlo exceeds this plateau, reaching $\rho = 0.986$ at 152 trials, 0.992 at 304 and 0.996 at 609, as its variance shrinks with $\NT$. The cost ratio is highest at smaller $N_\phi$, and \AM
{} is eight times cheaper at $N_\phi = 5$. Monte Carlo reached parity with alias mass in every bootstrap draw.

\subsection{Alias Rates From Five-fold Cross Validation}

\subsubsection{Short Bin Alias Rates}
The designed cadence (mean over the five seed replicates per fold) in the short bin has a lower alias rate than log and uniform spaced baselines across each $N$, with no 95\% bootstrap interval including zero. The period recovery gains are larger for  $N \in \{8, 9\}$ (smallest $\Delta \AR = 0.067$), and smaller for $N \in \{10, 11, 12\}$ (smallest $\Delta \AR = 0.045$). Gains from design are 8.1--12.2 percentage points over uniform cadences, and 4.5--6.7 points over log. In absolute terms, the design recovers 43\% of periods at $N = 8$ (log 36\%, uniform 32\%) and 54\% at $N = 12$ (log 49\%, uniform 45\%). Corresponding \emph{relative} gains in period recovery rates $R = 1 - \AR$ are  9.5--18.5\% over log, and 18.4--35.2\% over uniform, reaching the low end in the $N \in \{10, 11, 12\}$ group. These gains are robust, with the gain over uniform moving by at most 0.8 points across five seed replicates across $N$. The design beats all 20 random min-gap cadences at every $N$, with a 1.9--3.7 point advantage over the best random cadence chosen on the holdout set. No random cadence of 10,000 chosen on the holdout set has a lower \AR{} than the designed cadence; only 0.18\% get within 2 points for $N = 8$ and $1.4 \%$ ($144/\text{10,000}$) get within 2 points at $N = 12$. Full results from the cross validation are shown in Table \ref{tab:crossval}.

\begin{table*}[tp]
    \centering
    \setlength{\tabcolsep}{3pt}
    \caption{Five-fold cross-validation of alias mass-guided cadence design on the short bin. Each entry is $\Delta \AR = \AR(\text{fixed}) - \ARbar(\text{design})$, the held-out alias rate of the fixed cadence named in the column (uniform or log spacing over the 8\,h night) minus that of the optimized design, on the same asteroids and noise draws. Positive values mean the design recovers periods at a rate $\Delta \AR$ greater than the baseline. The 95\% two-level bootstrap interval over asteroids (5000 draws from asteroids, and replicate winners within folds) is in brackets. $^\dagger$: interval contains 0.}
    \label{tab:crossval}
    \setlength{\tabcolsep}{3pt}
\begin{tabular*}{\textwidth}{@{\extracolsep{\fill}}crrrrrr@{}}
\toprule
 & \multicolumn{2}{c}{All ($n=165$)} & \multicolumn{2}{c}{$P<\Psplit$ ($n=44$)} & \multicolumn{2}{c}{$P\geq \Psplit$ ($n=121$)} \\
\cmidrule(lr){2-3} \cmidrule(lr){4-5} \cmidrule(lr){6-7}
$N$ & vs uniform & vs log & vs uniform & vs log & vs uniform & vs log \\
\midrule
8 & +0.112 & +0.067 & +0.370 & $-$0.003$^\dagger$ & +0.018$^\dagger$ & +0.093 \\
 & {\footnotesize[+0.076, +0.149]} & {\footnotesize[+0.049, +0.085]} & {\footnotesize[+0.298, +0.441]} & {\footnotesize[$-$0.029, +0.021]} & {\footnotesize[$-$0.009, +0.045]} & {\footnotesize[+0.073, +0.114]} \\[2pt]
9 & +0.122 & +0.067 & +0.376 & +0.005$^\dagger$ & +0.029$^\dagger$ & +0.090 \\
 & {\footnotesize[+0.086, +0.159]} & {\footnotesize[+0.050, +0.084]} & {\footnotesize[+0.309, +0.441]} & {\footnotesize[$-$0.016, +0.025]} & {\footnotesize[$-$0.002, +0.060]} & {\footnotesize[+0.070, +0.111]} \\[2pt]
10 & +0.086 & +0.049 & +0.303 & $-$0.004$^\dagger$ & +0.007$^\dagger$ & +0.068 \\
 & {\footnotesize[+0.050, +0.123]} & {\footnotesize[+0.033, +0.065]} & {\footnotesize[+0.246, +0.360]} & {\footnotesize[$-$0.024, +0.017]} & {\footnotesize[$-$0.029, +0.045]} & {\footnotesize[+0.049, +0.087]} \\[2pt]
11 & +0.081 & +0.045 & +0.244 & +0.007$^\dagger$ & +0.022$^\dagger$ & +0.059 \\
 & {\footnotesize[+0.051, +0.112]} & {\footnotesize[+0.030, +0.061]} & {\footnotesize[+0.190, +0.298]} & {\footnotesize[$-$0.010, +0.026]} & {\footnotesize[$-$0.008, +0.052]} & {\footnotesize[+0.039, +0.081]} \\[2pt]
12 & +0.096 & +0.049 & +0.279 & +0.010$^\dagger$ & +0.029 & +0.063 \\
 & {\footnotesize[+0.062, +0.130]} & {\footnotesize[+0.031, +0.068]} & {\footnotesize[+0.211, +0.351]} & {\footnotesize[$-$0.007, +0.027]} & {\footnotesize[+0.0001, +0.059]} & {\footnotesize[+0.040, +0.087]} \\[2pt]
\bottomrule
\end{tabular*}

\end{table*}
\subsubsection{Sub Band Alias Rates}
\begin{figure*}[tp]
    \centering
    \includegraphics{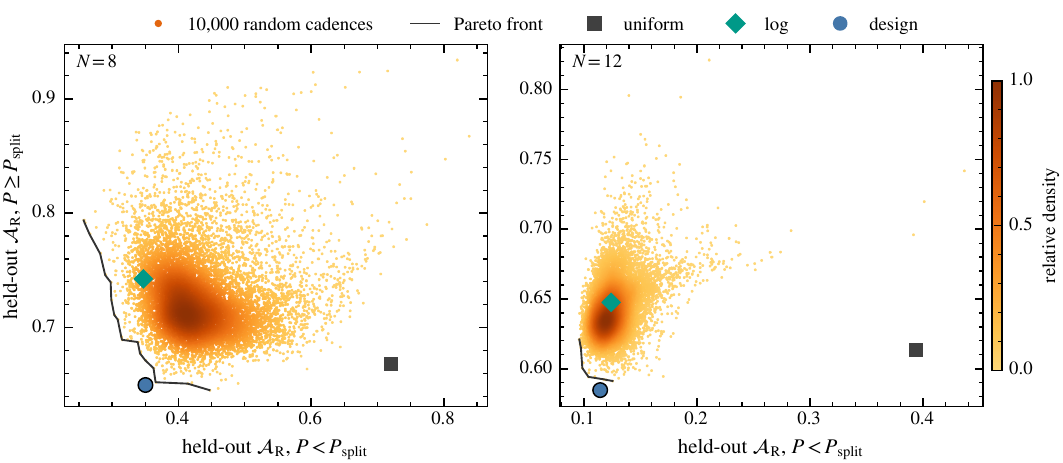}
    \caption{Alias rates split across  $P = \Psplit$ for designed cadences, log and uniform baselines, and $\text{10,000}$ random cadences for $N \in \{8, 12\}$. Random cadences are colored by their 2-D density. The designed cadence, displayed as a circle, falls below the Pareto frontier of the random cadences; the log cadence, displayed as a diamond, falls within the center-left random cloud; and the uniform cadence is on the lower far-right  side of the graph. The held-out \AR{} for the designed cadence (below, above $\Psplit)_N$ is $(0.350, 0.650)_{N=8}, (0.115, 0.585)_{N=12}$.}
    \label{fig:tradeoff}
\end{figure*}

Within the two sub bands split by $\Psplit$, the designed cadence roughly matches the best baseline cadence; however, in both cases that baseline is not well suited for the other sub band, as shown in Figure \ref{fig:tradeoff}. In the $P < \Psplit$ bin, the cadence designed for the entire short bin is statistically indistinguishable from the log baseline, while besting uniform by 24.4--37.6 points (all intervals exclude 0). In the $P \geq \Psplit$ bin, the designed cadence is a median 2.2 points better than the uniform baseline across $N$, with $4/5$ of the $95\%$ intervals including zero, while beating log by 5.9--9.3 points (all intervals exclude zero). This optimization is not trivially solved by chance, as none of the 10,000 random min-gap cadences have a lower $\AR$ than the design cadence in both bands; while some are better in one sub band, they are worse than design in the other. No random cadence of the 10,000 dominates the design in both sub bands, although the objective did not require this. Thus we can consider the design objective to be somewhat Pareto efficient.

\subsubsection{Five-Fold Cross-Validation Generalization}
Differences between $\AR$ on the four folds trained on and the $\AR$ on the holdout fold are small for the design cadence in each of the five folds, with average differences $\ARbar^\mathrm{holdout} - \ARbar^\mathrm{train}$ for $N = 8$--$12$ of $\{+0.008, +0.007, +0.015, +0.006, -0.001\}$, (Figure~\ref{fig:generalization}, Appendix~\ref{app:supp}). Uniform and log baselines also barely deviate across folds, as expected for cadences set without consideration for the data.

\subsubsection{Structure in Designed Cadences}
\label{subsubsec:structure}

\begin{figure}[htbp]
    \centering
    \includegraphics{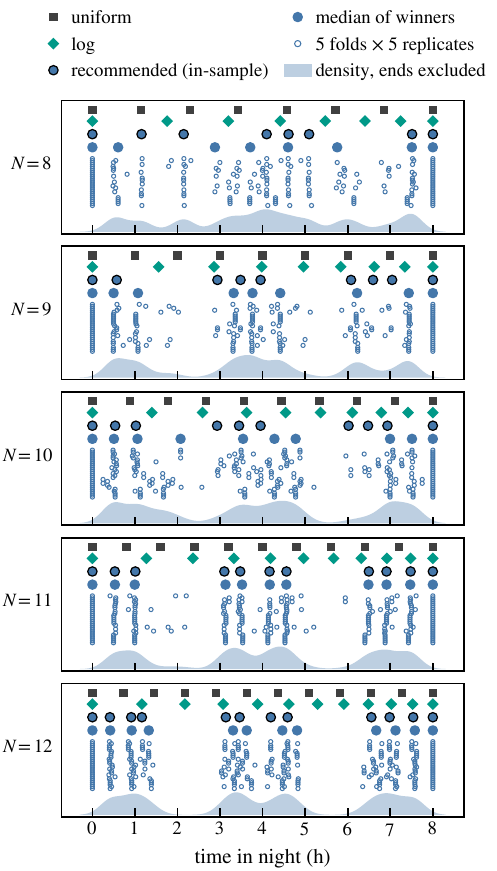}
    \caption{Cadence placement across $N$ (rows) for baselines and the five replicate cadences designed in each of the five folds, their medians, and an in-sample \emph{recommended cadence}, compared to log and uniform baselines. A KDE estimate of five fold designed cadences that excludes the pinned first and last observations appears on the bottom of the graph for each $N$.}
    \label{fig:cadences}
\end{figure}

While cadences roughly cluster at the start, middle, and end of the 8 hour observing window, that structure becomes more well-defined as $N$ increases. The number of replicate winners (5 folds $\times$ 5 seeds) that have three clusters separated by gaps longer than 1 hour (which I call \emph{1-hour structured cadences}) increases monotonically with $N$: $0/25$ are 1-hour structured when $N = 8$ and $25/25$ are 1-hour structured when $N = 12$ (0, 4, 15, 21 and 25 of 25 for $N = 8$--12; Figure~\ref{fig:cadences}).

\subsection{Half-Period Failures}
\label{subsec:halfperiod}
\begin{figure}[htbp]
    \centering
    \includegraphics{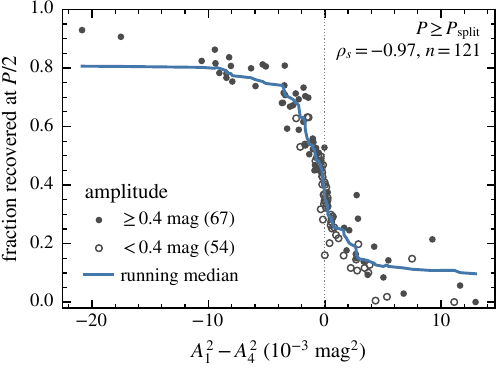}
    \caption{The fraction of noise trials recovered at $P/2$ under the uniform cadence against $A_1^2 - A_4^2$ of the truth model, for the 121 asteroids with $P \geq \Psplit$ (held out, averaged over $N = 8$--12). Filled points have truth-model amplitude $\geq 0.4$ mag (67 asteroids), while unfilled points have $< 0.4$ mag (54). The line shows the running median over 31 asteroids, and the dotted line is at $A_1 = A_4$. Spearman $\rho_s = -0.97$.}
    \label{fig:harmonic}
\end{figure}

As noted in Section~\ref{subsubsec:falc_recovery}, half period failures (barring the 5\% tolerance window) only occur with $P>\Psplit$ with this recovery algorithm implementation's frequency grid. These failures make up the majority of aliasing above \Psplit: when the truth Fourier model has $A_4 > A_1$ ($n = 69$), the half-period alias rate rises with $N$ for every cadence (uniform $0.472 \to 0.758$, design $0.552 \to 0.661$), while other aliases become less prevalent (uniform $0.251 \to 0.028$). With $A_4 \leq A_1$, the half-period alias rate stays steady at 0.19--0.33 (Table~\ref{tab:halfperiod}, Appendix~\ref{app:supp}). This follows from the result\footnote{This result is for sampled harmonics that are orthogonal. It holds as a strong approximation in this case with $N =$ 8--12 and irregular sampling, and is validated on this simulation.} that, with a 2nd order Fourier fit, $\mathrm{RSS}(2f_0) - \mathrm{RSS}(f_0) = (N/2)(A_1^2 - A_4^2)$: the second harmonic amplitude for $f_0$ is the first harmonic amplitude for $2f_0$ and thus they cancel out, leaving the difference between the fourth and first harmonic amplitude as the residual. As seen in Figure~\ref{fig:harmonic}, the Spearman rank correlation between half-period alias rate and that residual $A_1^2 - A_4^2$ is strongly negative, with $\rho = -0.969$ averaged over $N$. The half-period rate under the uniform cadence is 0.600 for asteroids with $A_4 > A_1$, and otherwise 0.214. This is consistent with the photometry, as 51/69 of the 4th harmonic-dominant asteroids favor $A_4 > A_1$ by over $2\sigma$ photometrically. $A_1$ is much less prominent, with median $A_1 = 0.024 \, \mathrm{mag}$, below the noise used in this study for period recovery. Cadence can affect half-period rates significantly, as the spread is 0.21--0.27 across 23 cadences (20 random plus design, uniform, \& log, see Table \ref{tab:halfperiod} for pooled rates) in comparison to a spread of 0.07--0.08 from noise.

\subsection{Uniform Spacing Aliasing}
\label{subsec:mechanism}

\begin{figure*}[tp]
    \centering
    \includegraphics{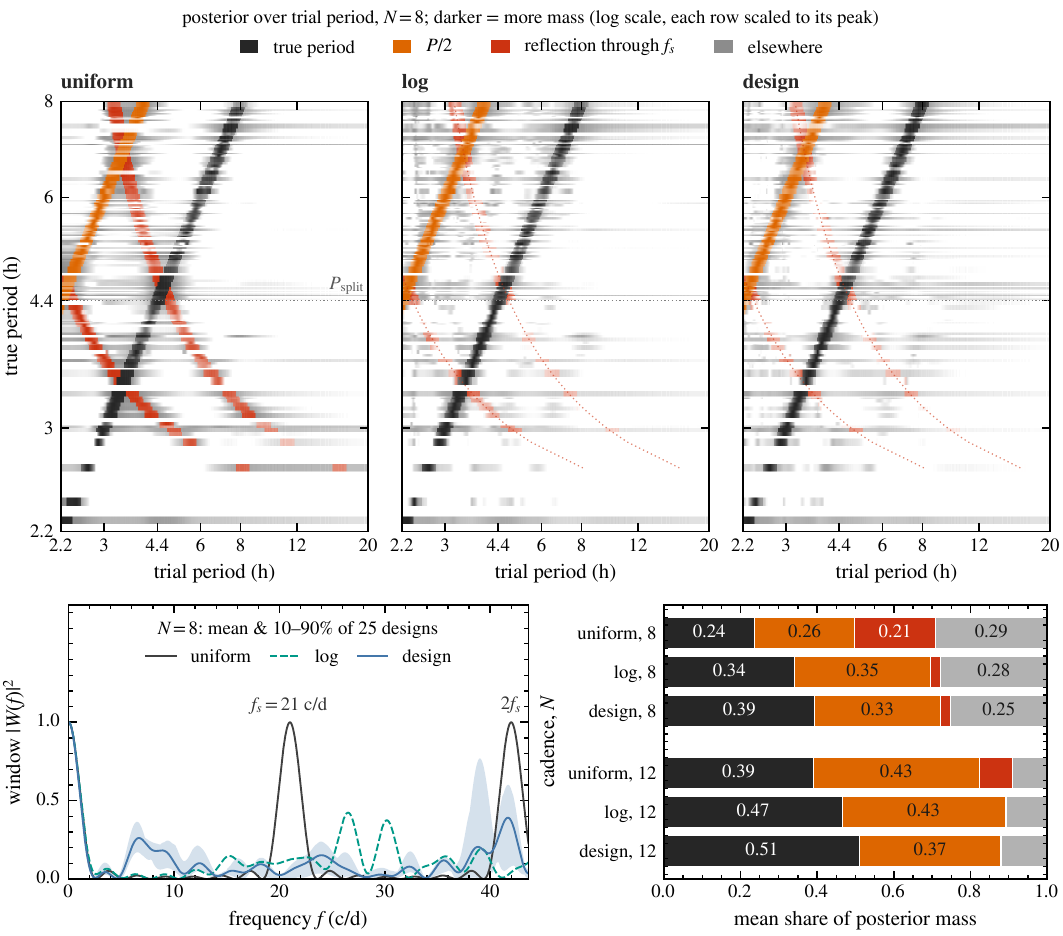}
    \caption{Posterior mass of each cadence. Top: posterior over trial period at $T = 2\sigma^2$ (Equation~\ref{eq:boltzman_posterior}), averaged over 16 rotation phases, for every short-bin asteroid at its true period, at $N = 8$, under the uniform, log and designed cadences. Each pixel is colored by the class its trial period falls in for that asteroid (within 5\% of the true period, of $P/2$, or of the reflection, or elsewhere), and its darkness is the posterior on a log scale, with each row normalized to its peak. Equal spacing samples at $f_s = (N-1)/\Delta t_\mathrm{obs}$ (21\,c/d at $N = 8$), which reflects the light curve's second harmonic to $|2f_0 - f_s|$; the reflection is the set of trial periods whose first or second harmonic lands there, and its position is dotted on the log and design panels for comparison. Design rows use the five replicate winners of each asteroid's own held-out fold. Bottom left: window function  $|W(f)|^2$ (Equation~\ref{eq:window}) at $N = 8$, given for baselines as well as the mean and 10--90\% range of the 25 designs. Bottom right: mean share of the posterior mass in each class, for each cadence at $N = 8$ and 12.}
    \label{fig:mechanism}
\end{figure*}

Equally spaced exposures over an $\Delta t_\mathrm{obs} = 8$ hour window create a sharp peak in $|W(f)|^2$ at the sampling frequency $f_s = (N-1)/\Delta t_\mathrm{obs}$, giving 21 c/d at $N = 8$ and 33 c/d at $N = 12$ (bottom left of Figure~\ref{fig:mechanism}). Log and designed cadences are unevenly spaced and thus have no common sampling frequency, so their $|W(f)|^2$ at $f_s$ for their $N$ are very low, $< 0.2$, in contrast to the central peak at $|W(0)|^2 = 1$, while for uniform cadences $|W(Mf_s)|^2 = 1$ for any integer $M$. In the top panel of Figure \ref{fig:mechanism}, the $f_s$ mirrors across the light curve's second harmonic $2f_0$, just as it does with $f_0$, giving split frequencies $|2 f_0 - f_s|, |f_0 - f_s|$ show more strongly in the uniform cadence than in the log or design cadences \citep{vanderplasUnderstandingLombScargle2018}. While both log and designed cadences remove the $\pm f_s$ alias (0.026 vs 0.026  posterior mass at $N = 8$), the design moves less posterior mass elsewhere at $N =8$  (0.252 vs 0.278) and less mass at $P/2$ at $N = 12$ (0.367 vs 0.425) as shown in the bottom right of Figure~\ref{fig:mechanism}. 

\subsection{Recommended Cadence}
\label{subsec:recommended}
As discussed in Section~\ref{subsubsec:structure}, designed cadences have a distinctive structure that clusters them into three groups. These in-sample cadences are no exception, with three clusters following that structure at $N = 9, 11, 12$, although they differ slightly from the five fold results as shown in Figure~\ref{fig:cadences}. In sample, gains over uniform (considered to be upper bounds) from $N =$ 8--12 are 12.2, 13.2, 10.2, 9.1, 9.7 points, as compared to holdout gains from cross validation seen in Table~\ref{tab:crossval} of 8.1--12.2 across $N$. A held-out alias rate can be inferred from the five fold results in Table~\ref{tab:crossval}.

\begin{table}[htbp]
    \centering
    \caption{Recommended cadences designed and selected on the full short bin ($n = 165$) for an 8-hour observing night. No \AR{} is shown, as there are no validation asteroids. All cadences respect the min-gap projection. The cadences are optimized for the population, loss function, and configuration of Section~\ref{subsec:optimization_problem}, and should be re-optimized for any other. Times are given in hours.}
    \label{tab:recommended}
    \begin{tabular}{@{}crrrrr@{}}
\toprule
 & \multicolumn{5}{c}{$N$} \\
\cmidrule(l){2-6}
Exposure & 8 & 9 & 10 & 11 & 12 \\
\midrule
1 & 0.00 & 0.00 & 0.00 & 0.00 & 0.00 \\
2 & 1.15 & 0.57 & 0.53 & 0.53 & 0.41 \\
3 & 2.15 & 2.94 & 1.02 & 1.01 & 0.91 \\
4 & 4.09 & 3.48 & 2.93 & 3.10 & 1.16 \\
5 & 4.61 & 3.95 & 3.45 & 3.47 & 3.14 \\
6 & 5.09 & 6.08 & 3.95 & 4.16 & 3.46 \\
7 & 7.51 & 6.59 & 6.02 & 4.56 & 4.19 \\
8 & 8.00 & 7.04 & 6.48 & 6.50 & 4.59 \\
9 &  & 8.00 & 6.93 & 6.91 & 6.55 \\
10 &  &  & 8.00 & 7.48 & 6.98 \\
11 &  &  &  & 8.00 & 7.54 \\
12 &  &  &  &  & 8.00 \\
\bottomrule
\end{tabular}

\end{table}

\section{Discussion}
Alias mass ranks cadences with $\rho_\AM \approx$ 0.93--0.98 (as well as 96-trial Monte Carlo at $N = 12$) without any noise simulation, reaches low regret on average (at $N = 8$, 2.6 points with 5 training asteroids and 0.54 with 50) with a very small (and thus cheap) population prior, and does so tuned directly to the recovery method used. These properties suit it well to use as both a cheap, coarse ranking method for a large set of candidate cadences and strong, low-noise optimization loss for specified cadence design problem. 

Computation of a posterior for period recovery helps us go beyond recovery simulations and analytic understandings of aliasing \citep{vanderplasUnderstandingLombScargle2018}, and ask probabilistic questions about how different cadences affect different specific aliases in different populations: we can now measure how much posterior mass the sampling frequency holds for any frequency on a given set of asteroids (for uniform spacing at $N = 8$, 0.210 [0.183, 0.238] of the posterior lies on the $f_s$ reflection, against 0.237 on the true period). The designed cadence, without any explicit structure given around the sampling reflection, matched log's posterior mass on it (0.026 against 0.026 at $N = 8$, from 0.210 under uniform spacing), largely removing that alias as a byproduct of the \AM{} optimization.

\subsection{Computational Cost and Monte Carlo}

The most robust period recovery testing uses Monte Carlo simulations to estimate the efficacy of a given cadence. This method's error decreased with $\NT$, falling at binomial error $1/\sqrt{\NT}$. I show that these can be rank-approximated (measured with raw Spearman $\rho$) with high accuracy using the alias mass of the profile posterior. Since the dominant computational cost of the Monte Carlo simulation is the repeated light curve fitting at different grid points and Monte Carlo realizations to get RSS values, the computational cost of the probabilities and resulting alias mass is little beyond the fits that Monte Carlo already performs. As this approach averages alias mass over the prior population, individual noise effects are at least partially averaged, so no noise trials are needed to implement this approach.\footnote{The final choice among the 12 optimized candidates uses a 500-trial Monte Carlo run (Appendix \ref{ap:selection}).} The combination of extracting more information from the same computational expense and using a  noiseless fitting approach compensated for by averaged noise gives a high-fidelity cadence ranking approach without the need for noisy aliasing simulations. 

\subsection{Direct Optimization}
The \citet{hansenCompletelyDerandomizedSelfAdaptation2001, hansenCMAEvolutionStrategy2023} \cmaes{} evolutionary method is used in this paper due to its global adaptability, robustness to getting stuck in minima, and the ease of applying constraints directly to the optimization process. For a given generation with distribution $\mathcal{N}(\boldsymbol{\mu},\mathbf{C})$, where $\boldsymbol{\mu}$ is the mean vector and $\mathbf{C}$ is the covariance matrix, every cadence is projected onto the 15-minute minimum gap structure before evaluation (see Section \ref{subsec:projection}), so the method can safely traverse sharp boundaries and observing constraints. Because of $\AM$'s cheap computational cost, this approach can be used for direct optimization: \cmaes{} is preferred for basin-hopping and global search, while a gradient-based optimizer like L-BFGS \citep{nocedalUpdatingQuasiNewtonMatrices1980} can finish local evaluations, taking advantage of \AM{}'s analytic gradient. While \cmaes{} is well-matched to this specific few-dimensional problem with many local minima, its current parameterization with each observation as a free parameter is likely suboptimal for larger, higher-dimensional problems (with higher $N$ values), as \cmaes{} is $\mathcal{O}(\alpha N^2 + \beta N^3)$, and does not exploit the gradient information enabled by $\AM$'s analytic differentiability that becomes more useful in higher dimensions. For future survey-scale work with larger $N$, cheaper gradient-based methods can better scale to the dimensionality of the problem, while re-implementation of the \AM{} code through the weighted window function could give implicit sublinear scaling with $N$ for large surveys.

\subsection{Ranking}

The alias mass-based approach is particularly powerful for the cadence-as-output situation. Given a set of cadences that satisfy a given set of observing constraints, alias mass can reliably rank cadences at 1/6 the projection rows and $4.5\times$ less wall time on a T4 than Monte Carlo of equal $\rho$ at $N = 12$ (Section~\ref{subsec:cost}), leaving only the top candidates for costly simulation without loss of reliability. In the majority of cases where ranking is needed for cadences, the simulation step is not necessary, as \AM{} has 0.0008 top-5 regret in \AR{},\footnote{Held out gains have much wider uncertainties than this ranking number, ranking error is much smaller in comparison. Even two $\NT = \text{4,096}$ Monte Carlo references only agree at $\rho = 0.998$. Monte Carlo is thus only needed when the \emph{full} ranking of cadences matters (which is seldom), a calibrated value for \AR{} is needed, or when other useful measurements can come from simulations. Not many astronomers have as many telescopes as they'd like to have.} but may provide reassurance in practice to anxious astronomers. This approach is inexpensive enough to implement in situations where full cadence simulation would otherwise be prohibitively expensive, and flexible enough that it can very likely outperform pure window-function theory based metrics by using population priors and formulations tuned to recovery  methods. I am at the moment not aware of any existing analytic, differentiable metrics for cadence ranking validated on Monte Carlo simulations with near-zero regret with significant cost improvements.

In cadence-as-input situations, alias mass-based ranking can determine which sets of cadences are acceptable as scheduling constraints, or act as a soft constraint for ranking different observation plans that fulfill the requirements. The \citet{lubinAstroQAutomatedScheduling2025} constraint scheduler currently used on Keck takes cadence as input, but does not consider how cadences interact with the schedules it proposes. While spectral-window purity tests \citep{lundMetricsOptimizationLarge2016} are cheap, and simulations are expensive, alias mass-based ranking can be used to further refine the scheduling process to prioritize observations that are most likely to succeed in their frequency-domain objectives while working within existing scheduling protocols. If validated on survey scale data, alias mass could potentially be applied to LSST scheduling, where the first evaluation of light-curve recovery used only sinusoidal light curves, likely biasing recovery predictions upwards \citep{flemingRotationalLightcurveRecovery2026}.

\subsection{Limitations}
\label{subsec:limtations}
Generalization is shown by five-fold cross-validation within a single population, with folds balanced by the \texttt{DISCO} energy test. Whether a cadence designed on this mostly main-belt corpus (58 of its 165 asteroids are near-Earth) transfers to another population, such as near-Earth asteroids, is not tested here. 

The \alcdef{}/\lcdb{} merged corpus contains significant observational biases, and is solely amalgamated from ground-based photometry. This means that the population level distribution is biased towards SNR-sufficient (brighter), medium-to-short period asteroids which do not have periods at common alias frequencies  (see \citet{masieroThousandAsteroidLight2009} for the debiased period and amplitude distributions). At $\sigma = 0.04$\,mag most of this population has detectable amplitudes, so its period recovery is limited by aliasing more than by noise; this defines the area where cadence design is most operationally useful.  Accordingly, this population, while serving as a useful optimization target as it is for the most part representative of the main observable population, is not representative of the debiased main-belt population of \citet{masieroThousandAsteroidLight2009}, and should not be interpreted as such. One recovery method is used here on simulated light curves (\falc{} with $K = 2$, white Gaussian noise $\sigma = 0.04$ mag, and one 8 hour night). I did not use informative parametric priors on the amplitude, shape, or period distributions for period recovery, because that is not what this paper validates.

\subsection{Using the Recommended Cadence}

The recommended cadence is designed with strict scoring. If you count $P/2$ aliases as correct, a rule these designs were not optimized for, log cadences do about as well as designs from this paper for $N \geq 10$, and uniform cadences still recover the fewest periods. If weather is uncertain for the night, consider using a plan for a larger $N$ than you think you need, or running different configurations so you have a backup plan. You can rerun the optimizer with a different loss or prior population to design cadences for your specific observing goals and setup; designs are fast enough that you can run them while you are taking observations if needed.

\paragraph{Near-Earth asteroids.} The recommended cadences are tuned to a corpus of mostly main-belt, ground-based light curves with periods of 2.2--8\,h, and should not be considered optimal for near-Earth asteroids, for which the single-night case is common, without necessary validation. Applying the method to them would need modifications: a population prior built from well-characterised near-Earth asteroids, which need not be large, since about 50 asteroids bring the held-out excess within 0.3--0.5 points of the full training set on average (Appendix~\ref{subsubsec:prior_size_results}); a period grid extending below the 2.2\,h spin barrier, since many small asteroids rotate faster \citep{pravecFastSlowRotation2000}; and validation against truth models whose phase angle changes during the night, which the simulation here holds fixed. While the first two modifications are inputs to the released code, the third requires extending the validation regime through changes to the simulation.

\subsection{Trying this Framework Elsewhere}

While in this paper, I describe the application of alias mass to asteroid rotational period recovery, the general framework I implement does not depend on any specific approximations or choices I made; this is but one implementation of a new framework for cheap, low-regret Bayesian Decision-Theoretic cadence design for periodic signal recovery. This can be applied in a cadence optimization pipeline where:

\begin{enumerate}
    \item A population prior over light curve parameters with true period labels is either ascertained or constructed using archival data so that it can be subsampled arbitrarily from its light curve function $g(\phi)$.
    
    \item An objective function related to period recovery is defined in terms of or adjacent to the scientific goal.
    
    \item A motivated loss function is derived from the means of calculating the objective function, and evaluated on the prior.
    
    \item An optimization algorithm is used that can find robust optima in a noisy, non-convex cadence landscape.

    \item The optimal cadence estimate is then compared with current strategies with an out-of-sample test.
\end{enumerate}

The core ingredients of this framework are 1) determining your final scientific objective,\footnote{This objective may very well be multifaceted in terms of multiple populations (for which you would need to determine some weighting scheme that assigns specific scientific value to different populations or no-regression rule that tries to please everyone's science case) or in terms of the physical characteristics your model attempts to fit, or even some amalgamation of interrelated objectives.} 2) characterizing your data analysis process as well as your observation target(s), and data gathering equipment/procedures as a joint decision model 3) deriving a Bayes Risk proxy from your decision model,
\footnote{An example of what this means comes from Cepheid variable stars. Let's say you know that you are not going to include a Cepheid in your $H_0$ fit if it has a period uncertainty above a certain level, as you've determined empirically from previous studies that the period uncertainty cutoff is at $\simeq 5$ observations taken. A naïve EIG estimator on $H_0$ alone that does not consider your data analysis process could assume that a cadence observing 20 Cepheids with three observations each is more informative to your $H_0$ model than one that gives five Cepheids $\simeq 12$ observations each. In this case, your decision model would be the quality filters you use for data \emph{followed by} the $H_0$ estimation method you use. If your scientific objective is to reduce the $\sigma$ of your $H_0$ estimates with those 60 observations, then the 20 Cepheids with three observations wouldn't contribute to your decision model even if they could in theory add to your $H_0$ model, since they \emph{also} interact with the quality gates in your model.}
and 4) using your proxy to design and evaluate experiments on your target population(s). Addressing misspecification directly through cadence design is particularly powerful, as practically no astronomical models are properly specified to the point where misspecification is trivial, the choice of observational design is often both more easily controlled and more irreversible than the choice of analysis procedures in a field, and the work of building forward models for observational design also improves parameter estimation efforts.

\subsection{Future Work}
The simulation only covers single nights; future work could test the designed cadences on real light curves and extend the simulation to cover multiple nights with a slightly modified analysis method, which would directly concern its applicability to survey scale cadence ranking and design. In addition, scaling this method to larger datasets likely would require a more robust handling of uncertainty, with periodic Gaussian processes providing a compelling uncertainty model for unusual light curve shapes. Computation efficiency can further be achieved by distilling the $\big((\tilde{\boldsymbol{\theta}}, P), \phi_0\big)$ pairs greedily using cross validation to lessen evaluations needed per \AM{} call; preliminary tests (not detailed here) suggest at least another order of magnitude speed-up. Additional work can draw on Bayesian Adaptive Design to consider potential applications of \AM{} as a replacement for noise expectations.

\section{Conclusion}
\label{sec:concl}

Aliasing plagues asteroid period recovery, but no analytic design objectives yet account for the recovery method over a real population of light curves. I derive and validate alias mass, a high-fidelity rank proxy for the alias rate of a cadence, with Spearman $\rho = 0.979$ at $N = 12$ while costing $6.0_{-1.5}^{+2.3}$ times fewer projection rows than Monte Carlo of equal $\rho$. Using alias mass as a noise-free loss function gives a 9.5--18.5\% relative increase over log spacing (18.4--35.2\% over uniform) in held-out simulated period recovery rates for this regime that is not trivially solved by chance. These gains are possible because alias mass is specified decision-theoretically for the period recovery model and fully utilizes its population prior without significant generalization loss to the holdout set. Future approaches can extend the general decision-theoretic framework to other cadence design problems with misspecified recovery models.

\section*{Code Availability}
\label{sec:code_availability}
All code, results, figures and tables are archived on Zenodo (\href{https://doi.org/10.5281/zenodo.24771905}{doi.org/10.5281/zenodo.24771905}, v1.1.0) and developed at \href{https://github.com/HenryZimme/alias-mass}{github.com/HenryZimme/alias-mass}. The raw ALCDEF and LCDB inputs are archived at \href{https://doi.org/10.5281/zenodo.24736011}{doi:10.5281/zenodo.24736011}. Full results, figures, and tables are reproducible from the released code in approximately two hours on an NVIDIA T4 GPU.\footnote{GPU \emph{timings} naturally vary between runs within the uncertainty region, but numerics are consistent with a fixed seed.}

\begin{acknowledgments}

I'm grateful for the guidance and support of my advisor, José Manuel Zorrilla Matilla \orcidlink{0000-0002-6267-716X}. I'm also grateful for Joe Masiero \orcidlink{0000-0003-2638-720X}'s helpful feedback on the asteroid sample used and NEA framing. I'm quite thankful for Barry Madore \orcidlink{0000-0002-1576-1676}'s initial description of his approach to designing the cadence for the Hubble Space Telescope's key project, and his role in inspiring me to tackle the current assumptions in the field. I am in gratitude of the wealth of literature on connected topics that has existed before me. I'm glad databases like the \lcdb{} and \alcdef{} exist, and I'm grateful for software \texttt{numpy}, \texttt{scipy}, \texttt{pandas}, \texttt{CuPy}, \texttt{JAX}, \texttt{cma}, \texttt{matplotlib} and their creators. 

Over about nine months, I made all scientific decisions in this work, including the problem specification, literature review, derivations, methodology, interpretation, and communication of results. I delegated implementation of much of the code to Claude (Anthropic) models under my direction. I verified both that its semantics matched specifications and that it passed known-answer tests for core numerical functions. I take full responsibility for the results and the correctness of the code that produced them.
\end{acknowledgments}

\software{\texttt{numpy}, \texttt{scipy}, \texttt{pandas}, \texttt{CuPy}, \texttt{JAX}, \texttt{cma}, \texttt{matplotlib}}

\bibliographystyle{aasjournalv7}

\bibliography{alias-mass}

\begin{appendix}

\section{Optimization Details}
\label{app:optimization}
\subsection{\cmaes{}}
\label{subsec:cmaes}
I initialize it at 12  different cadences per $N, \textrm{fold}$ combination, with initial standard deviation $\sigma_0 = 0.8\,\mathrm{h}$. I use the \texttt{cma} package in \texttt{python} to perform the optimization. This runs in a free parameter space with a maximum $N_\mathrm{evals} = \text{4,000}$ evals per cadence, with early stopping if $\min \AM$ decreases by less than $10^{-5}$ over 25 generations, and up to 1,000 additional evals if $\AM$ is still improving.
\subsection{Initialization}
\label{subsec:initialization}
For each ($N$, fold) combination, I initialize at 12 discrete cadences: 4 are randomly determined within the constrained parameter $[0.0, 8.0]$ space, and 8 are determined by structural predictions for alias-reducing cadences (before being subject to projection, see Section \ref{subsec:projection}). The 8 are as follows : 
\begin{enumerate}
    \item Uniform spacing: Observations are spaced evenly over the observation window.
    \item Logarithmic spacing: Observations are clustered at the end of the observation window and the $\Delta t$ intervals between observations decrease logarithmically: $t_j = \Delta t_\mathrm{obs} \ln \left(1+ (e-1)\frac{j-1}{N-1}\right)$
    \item Exponential growth: $\Delta t$ values increase by a constant ratio $e$.
    \item Chebyshev: Placed at the extrema of Chebyshev polynomials (Chebyshev--Lobatto nodes), somewhat clustered at the start and end of the observation window.
    \item Two-burst: Two clusters of observations, centered around $t = 2$ hr and $t = 6$ hr. 
    \item Tripartite: Rigidly assigns observations to the start and ends ($\sim 30\%$ of exposures at 20--30 minute spacing from each end), while distributing the rest evenly across the middle.
    \item Geometric: $\Delta t$ values increase by a constant ratio $r = 1.5$. 
    \item Harmonic: Gaps shrink, following a harmonic series $\Delta t_j = \Delta t_\mathrm{obs}/(j\,\mathbb{H}_{N-1})$, where $\mathbb{H}$ is the harmonic number.
\end{enumerate}
\subsection{Projection}
\label{subsec:projection}
Before evaluating the loss function, each cadence is sorted by $t$ value, clipped to $[0.0, 8.0\,\mathrm{h}] $, pushed forward to satisfy 15-minute minimum gaps, compressed if that goes over $8.0\,\mathrm{h}$, and then the first and last time blocks are anchored to 0 and 8 hours, respectively.
\subsection{Loss Evaluation}
\label{subsec:loss_evaluation}
$\AM$ from Equation \ref{eq:bayes_proxy_loss} set as the loss function is evaluated on the set of training asteroids, with $p(f)$ given by Equation \ref{eq:boltzman_posterior} at the analytic temperature, as explained in Section
\ref{subsubsec:ranking}.
\subsection{Selection}
\label{ap:selection}
From the 12 optimized cadences, the  cadence with lowest $\AR$ over the four training folds given $\NT = 500$ is selected. This is done for each $N, \textrm{fold}, \textrm{replication}$, producing 25 design cadences per $N$.

\section{Supplementary Figures and Tables}
\label{app:supp}

\subsection{Corpus Filtering}
\begin{figure*}[tp]
    \centering
    \includegraphics{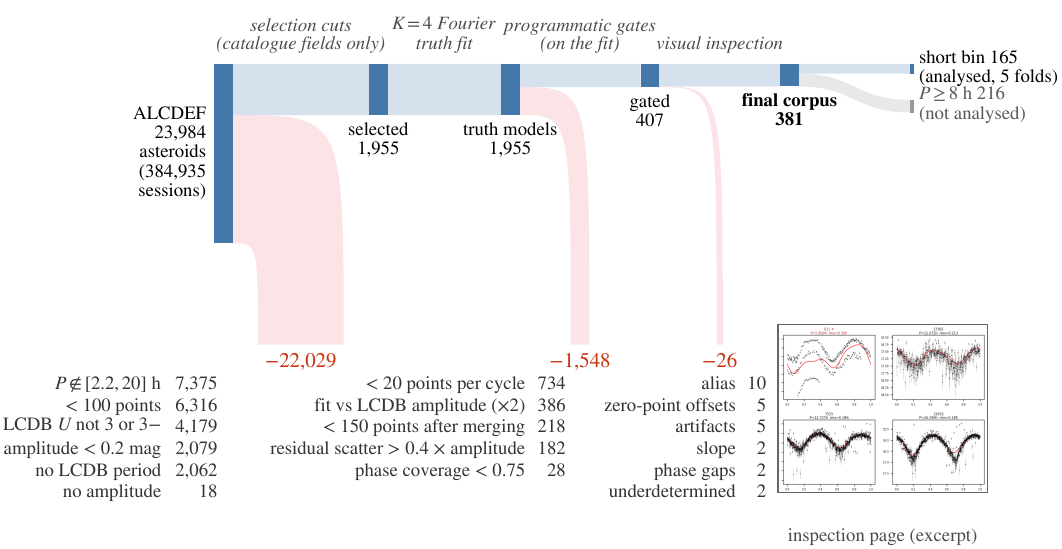}
    \caption{Sankey flow diagram showing the filtering pipeline for the merged \lcdb{}-\alcdef{} database. To visually display the later stages, the heights of the flow bands and nodes are scaled by $\sqrt{N_\mathrm{ast}}$. Each reason for exclusion in the filtering process is displayed, taking the 23,984 asteroids in the \alcdef{} database and concludes with 165 short bin asteroids for the full analysis. An excerpt from the visual used for final fit inspection is shown on the bottom right.}
    \label{fig:pipeline}
\end{figure*}

Figure~\ref{fig:pipeline} shows each filtering stage of Section~\ref{sec:methods}, from the parsed \alcdef{} sessions to the 165 short-bin asteroids.

\subsection{Generalization}
\begin{figure*}[tp]
    \centering
    \includegraphics{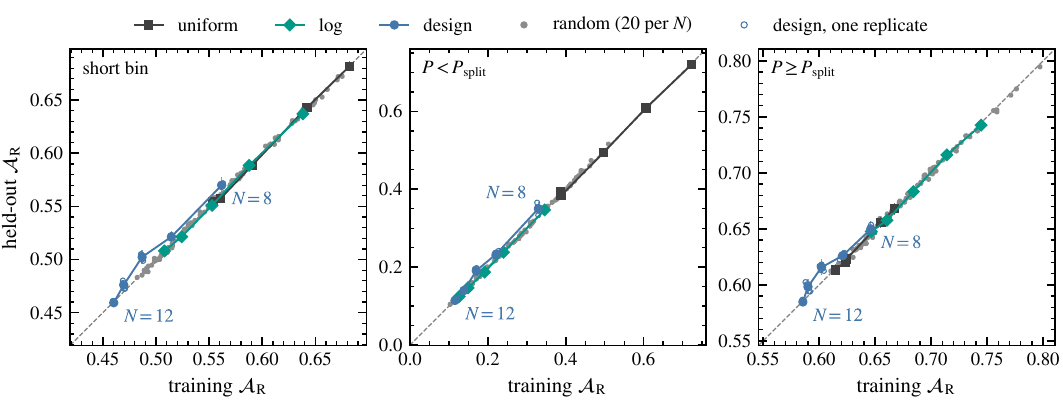}
    \caption{Training vs held-out \AR{} for the design, log, uniform, and 20 random cadences per $N$, split into short bin and above and below $\Psplit$. Per $N$, one blue ring is shown per optimizer seed, averaged over folds. Their average over seeds is shown as a blue circle.}
    \label{fig:generalization}
\end{figure*}

Figure~\ref{fig:generalization} compares training and held-out \AR{} for every cadence and $N$.

\subsection{Half-Period Failures by Harmonic Content}
Table~\ref{tab:halfperiod} splits the held-out failures above \Psplit{} into $P/2$ solutions and all others.

\begin{table*}[tp]
    \centering
    \caption{Held-out failure rates above \Psplit, sorted into half-period solutions ($P/2$) and all other failures, which together sum to \AR{}. Columns are the uniform, log and designed cadences and the mean of the 20 random min-gap cadences. Asteroids are partitioned by the truth model's harmonic content: $A_4 > A_1$ ($n = 69$) and $A_4 \leq A_1$ ($n = 52$).}
    \label{tab:halfperiod}
    \setlength{\tabcolsep}{3pt}
\begin{tabular*}{\textwidth}{@{\extracolsep{\fill}}crrrrrrrr@{}}
\toprule
 & \multicolumn{2}{c}{uniform} & \multicolumn{2}{c}{log} & \multicolumn{2}{c}{design} & \multicolumn{2}{c}{random} \\
\cmidrule(lr){2-3} \cmidrule(lr){4-5} \cmidrule(lr){6-7} \cmidrule(lr){8-9}
$N$ & $P/2$ & other & $P/2$ & other & $P/2$ & other & $P/2$ & other \\
\midrule
\multicolumn{9}{@{}l}{$A_4>A_1$ ($n=69$)} \\
8 & 0.472 & 0.251 & 0.593 & 0.176 & 0.552 & 0.135 & 0.548 & 0.202 \\
9 & 0.531 & 0.210 & 0.682 & 0.103 & 0.616 & 0.083 & 0.633 & 0.123 \\
10 & 0.556 & 0.179 & 0.735 & 0.064 & 0.652 & 0.064 & 0.677 & 0.084 \\
11 & 0.681 & 0.093 & 0.755 & 0.048 & 0.661 & 0.054 & 0.716 & 0.054 \\
12 & 0.758 & 0.028 & 0.776 & 0.036 & 0.661 & 0.048 & 0.730 & 0.046 \\
\midrule
\multicolumn{9}{@{}l}{$A_4\leq A_1$ ($n=52$)} \\
8 & 0.212 & 0.383 & 0.330 & 0.377 & 0.273 & 0.327 & 0.281 & 0.398 \\
9 & 0.218 & 0.323 & 0.312 & 0.312 & 0.263 & 0.266 & 0.294 & 0.325 \\
10 & 0.194 & 0.281 & 0.284 & 0.246 & 0.244 & 0.238 & 0.287 & 0.275 \\
11 & 0.213 & 0.203 & 0.253 & 0.212 & 0.223 & 0.220 & 0.286 & 0.216 \\
12 & 0.232 & 0.151 & 0.245 & 0.185 & 0.213 & 0.206 & 0.260 & 0.201 \\
\bottomrule
\end{tabular*}

\end{table*}

\subsection{Prior Size}
\label{subsubsec:prior_size_results}
\begin{figure}[htbp]
    \centering
    \includegraphics{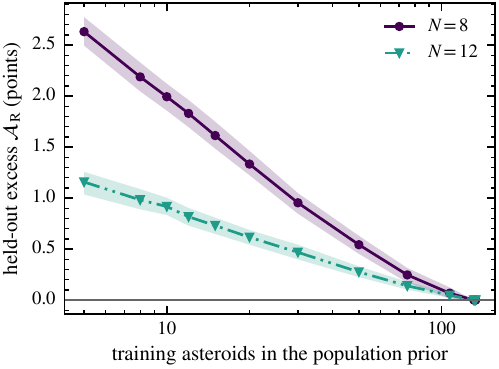}
    \caption{The held-out cost of choosing a cadence with a smaller population prior. In each fold, the best cadence of a pool by alias mass is picked using a random subset of the training asteroids. The vertical axis is its held-out \AR{} minus that of the full training set's pick, given in percentage points. Uncertainty regions are 95\% bootstrap intervals resampling (fold, pool) units and the subsets within them, and numbers are the mean over the five folds, 64 cadence pools and 200 subsets per size. At the full training set, excess = 0.}
    \label{fig:prior_size}
\end{figure}

The difference in \AR{} between the full training set and asteroid subsets decreases monotonically as the number of training asteroids approaches full size, as shown in Figure \ref{fig:prior_size}. For $N = 8$, it decreases from 2.63 points at 5 training asteroids (with 95\% of draws between $-1.8$ and $+7.9$ points) to 0.54 at 50 ($-2.5$ to $+4.8$) and 0.07 points at 107 training asteroids (anchored at 0 for 131--133 training asteroids). The same trend is observed for $N = 12$, with 1.16 points at 5 training asteroids and 0.05 points at 107.

\section{Sensitivity}

\subsection{Cadence Robustness}
\begin{figure}[htbp]
    \centering
    \includegraphics{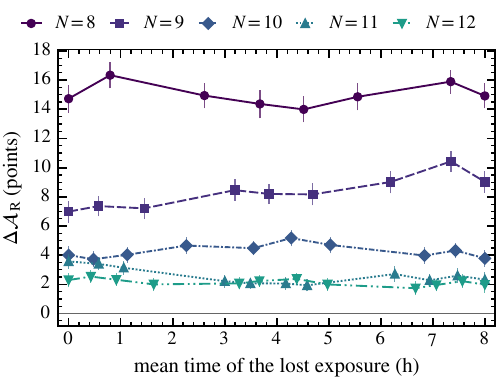}
    \caption{Increase in held-out \AR{} when one exposure is lost. The change in \AR{} when the $k$-th exposure (in time order) of each of the 25 cross-validation winners is removed is measured for each $N$, and the change in \AR{} is plotted at that exposure's mean time. Error bars are $\pm 1$ paired standard error over the asteroids. Losing any one exposure costs 14--16 points at $N = 8$ and 2--3 points at $N = 12$.}
    \label{fig:dropout}
\end{figure}

Figure~\ref{fig:dropout} shows the increase in held-out \AR{} when one exposure of each cross-validation winner is lost.

\subsection{Noise Scale}
\begin{figure*}[tp]
    \centering
    \includegraphics{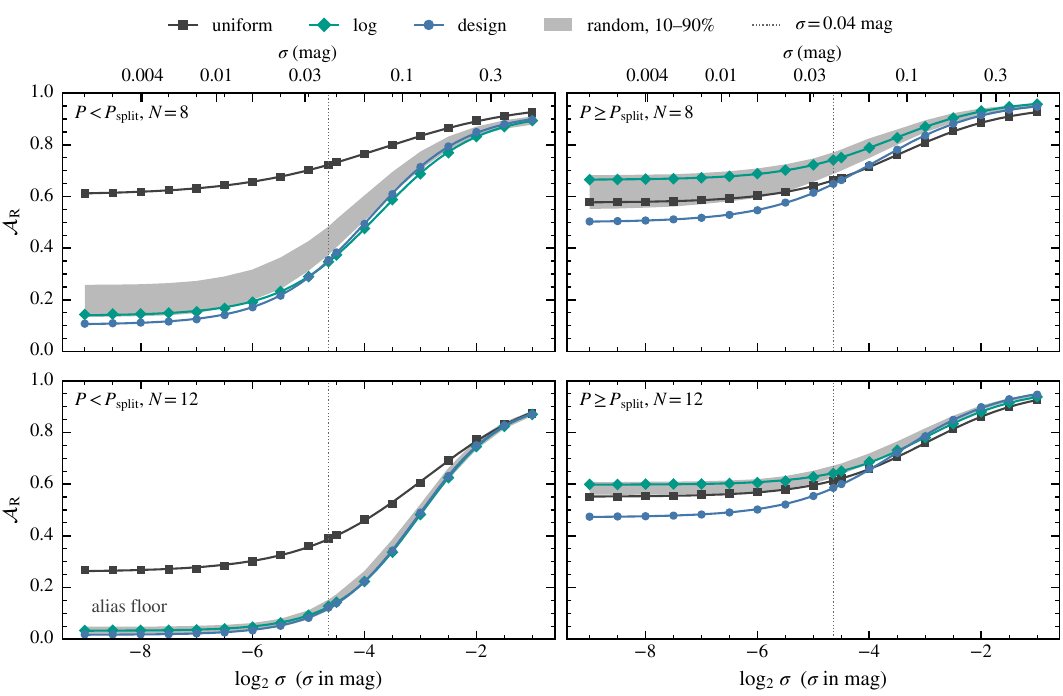}
    \caption{Held-out \AR{} against photometric noise $\sigma$ for the uniform, log and designed cadences, with the 10--90\% range of 20 random min-gap cadences in grey, at $N = 8$ (top) and $N = 12$ (bottom), below (left) and above (right) \Psplit. Points are measurements along the noise sweep (200 trials per noise level, $\sigma$ from 0.002 to 0.5 mag), and the lines are logistic fits, whose lower plateau is the noise-free alias floor. The dotted line is the  $\sigma = 0.04$ mag noise this paper uses.}
    \label{fig:signal}
\end{figure*}

\AR{} for design, uniform, log, and random cadences at $N \in \{8, 12\}$ are varied from $\sigma  =$ 0.002--0.5 mag ($\log_2(\sigma)$ from $-9$ to $-1$ in steps of 0.5), with 200 alias trials (Figure~\ref{fig:signal}). The lower plateau of each logistic fit is partially a measure of how misspecified and underconstrained the optimization problem is, as a properly specified model in the limit of $N\to \infty$ should have $\AR = 0$ when $\sigma = 0$. 
\newline

\end{appendix}

\end{document}